\documentclass[aps,floats,floatfix,showpacs,amssymb,prd,twocolumn,superscriptaddress,reprint,preprintnumbers]{revtex4-2}

\usepackage{array}[=2016-10-06]
\usepackage[normalem]{ulem}

\usepackage{amssymb,amsmath,verbatim,mathtools,needspace,enumitem,etoolbox,graphicx,physics,microtype,afterpage,xspace,tabularx,lmodern,multirow,bm,booktabs,nicefrac}
\usepackage{textcomp, gensymb}
\usepackage[algoruled]{algorithm2e}
\usepackage{aas_macros}
\usepackage[dvipsnames]{xcolor}
\definecolor{linkcolor}{rgb}{0.0,0.3,0.5}
\usepackage[unicode, colorlinks=true, linkcolor=linkcolor, citecolor=linkcolor, filecolor=linkcolor,urlcolor=linkcolor, pdfusetitle]{hyperref}
\usepackage{orcidlink}
\usepackage{mathrsfs}

\newcommand{\Id}{\mathbf{I}}
\allowdisplaybreaks

\begin{document}

\title{The limits of black hole spectroscopy}

\author{Jaime Redondo-Yuste}
\email{jredondo@princeton.edu}
\affiliation{Leinweber Forum for Theoretical Physics, Princeton University, Princeton NJ, USA}

\author{Sophia Yi}
\email{syi24@jh.edu}
\affiliation{William H. Miller III Department of Physics and Astronomy, Johns Hopkins University, Baltimore MD, USA}

\author{Emanuele Berti}
\email{berti@jhu.edu}
\affiliation{William H. Miller III Department of Physics and Astronomy, Johns Hopkins University, Baltimore MD, USA}

\date{\today}

\begin{abstract}
\noindent Black hole spectroscopy tests general relativity and the nature of compact objects by resolving several quasinormal modes (QNMs) in the postmerger gravitational wave signal. Current observations are already able to resolve one or sometimes two QNMs. Is there a fundamental limit to how many QNMs observation data can inform as detectors improve, or will we simply keep resolving more and more modes with increasingly louder signals? We address this question by modeling the ringdown as a linear Gaussian process in the mode amplitudes. We build physical priors for the amplitudes from post-Newtonian theory and fits to numerical relativity, then ask how much the data can add to this prior knowledge. Because the model is Gaussian, statistics such as the expected information gain and Bayes factor for each mode can be calculated analytically, even with hundreds of candidate QNMs. From this we define a count of detectable modes, which we show grows as the logarithm of the signal-to-noise ratio. The same calculation gives the order in which modes become detectable for different binary configurations. We provide a modular code (\href{https://github.com/jredondoyuste/mqnm.git}{\texttt{mqnm}}) that allows the user to predict the list of observable
QNMs as determined by their detection criterion of choice, and given arbitrary binary parameters and
signal-to-noise ratio, in a matter of seconds. 

\end{abstract}

\pagenumbering{arabic}

\maketitle

\section{Introduction}

Once two black holes (BHs) merge, the remnant settles rapidly into equilibrium in a ``ringdown'' process, like a struck bell. Working under the assumption that the spacetime geometry around merger time is perturbatively close to the final Kerr BH spacetime, linear perturbation theory is applicable and predicts that the gravitational wave (GW) emission is dominated by a superposition of damped sinusoids, dubbed quasinormal modes (QNMs)~\cite{Kokkotas:1999bd,Berti:2009kk,Berti:2025hly}. The frequencies of the QNMs are fully determined by the remnant BH mass and spin, and they admit a simple intuition as waves leaking off the BH light ring~\cite{1972ApJ...172L..95G,Echeverria:1989hg,Finn:1992wt,Cardoso:2008bp}. This has motivated the development of the so-called ``black hole spectroscopy'' program, a large body of work on characterizing these modes, extracting them from GW data, and using this information to test our understanding of gravity and BHs~\cite{Detweiler:1980gk,Dreyer:2003bv,Berti:2005ys,Berti:2025hly}. 

Current GW detectors have observed the ringdown stage in a few dozen events, with varying statistical significance. In the vast majority of these, even the most optimistic models can resolve only a single QNM~\cite{LIGOScientific:2026qni,LIGOScientific:2026fcf,LIGOScientific:2026wpt, LIGOScientific:2026oim}. A notable exception is GW250114, the loudest GW event to date, for which two modes have been observed~\cite{LIGOScientific:2025rid,LIGOScientific:2025wao}. Future detectors, on the other hand, are expected to observe signals that are orders of magnitude louder than current observations, opening the possibility of measuring many modes in the BH ringdown~~\cite{Berti:2007zu,Gossan:2011ha,Meidam:2014jpa,Berti:2016lat,Barausse:2020rsu,Ota:2021ypb,Bhagwat:2021kwv,Bhagwat:2023jwv,Gupta:2023lga,ET:2025xjr,Pitte:2026hfa}. While exciting for the prospects of testing general relativity, this poses a challenge: namely, there has thus far been no clear way to determine a priori the correct number of modes to include in ringdown analysis. Including more modes than are physically present puts us in danger of over-fitting, as noise fluctuations and nonmodal or dynamical content can be misinterpreted as additional stationary QNMs~\cite{Giesler:2019uxc,Bhagwat:2019dtm,Cook:2020otn,JimenezForteza:2020cve,MaganaZertuche:2021syq,Ma:2022wpv,Ma:2023cwe,Baibhav:2023clw,Nee:2023osy,Cheung:2023vki,Takahashi:2023tkb,Zhu:2023mzv,Giesler:2024hcr,MaganaZertuche:2024ajz,Mitman:2025hgy,Crescimbeni:2025ytx}. Including less modes has been shown to lead to biased amplitudes, and potentially to misinterpretation of signals as fake deviations from GR (see e.g.~\cite{Berti:2007zu,Baibhav:2017jhs,Baibhav:2018rfk,CalderonBustillo:2020rmh,Isi:2021iql,Capuano:2025kkl,Chandra:2025ipu}). 

These difficulties motivate a serious reflection on the practical utility of BH spectroscopy. A decomposition of the ringdown signal in terms of linear QNMs allows for a simple interpretation, and is extremely useful to test general relativity. However, if we cannot reliably access the remnant BH parameters using a QNM decomposition, then we are better off leveraging data-driven decompositions of the post-merger signal (see, for instance, the recent work in~\cite{Watarai:2026sqp}) or, perhaps better yet, testing coherence of the residuals against numerical relativity (NR) or other full-waveform approximants~\cite{LIGOScientific:2016lio,Vallisneri:2012qq,LIGOScientific:2019fpa,LIGOScientific:2020tif,LIGOScientific:2021sio,LIGOScientific:2026qni}. If we insist on using QNMs, we must make significant strides in understanding how much can actually be learned about individual modes given a ringdown observation, and therefore how much the model can truly be used to test the nature of gravity. Specific areas requiring further study include clearly determining how much information on QNM content is driven by observational data, as opposed to being prior-driven, and the extent to which we can delineate between the two at different SNRs. We must also make further progress in understanding the extent to which nonmodal content is correlated with, or can even be confused as, linear QNMs~\cite{Baibhav:2023clw,Nee:2023osy,Takahashi:2023tkb,Zhu:2023mzv}. After all, the major advantage of BH spectroscopy over NR-based residual tests is the interpretability of the QNM spectrum and our ability to compare it against spectra in modified theories. If we lose this interpretability on account of being unable to mitigate systematic effects, then we have arguably lost much of the advantage in doing BH spectroscopy at all. 

\begin{figure*}[t!]
    \centering
    \includegraphics[width=\linewidth]{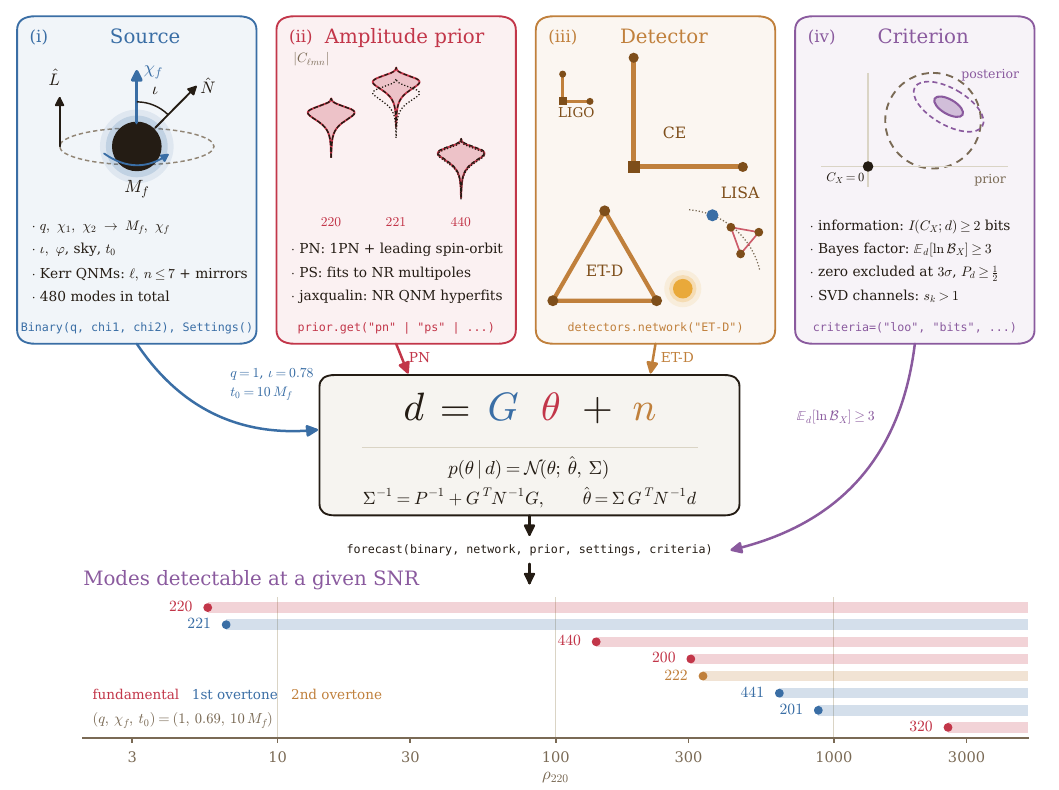}
    \caption{Summary of the framework presented in this work. The ringdown signal $d$ is constructed in terms of a matrix $G$, which contains the QNM frequencies (functions of the remnant BH mass $M_f$ and spin $\chi_f$); the QNM amplitudes $\theta$; and the detector noise $n$. Assuming that the model is Gaussian, the posterior for the amplitudes is known analytically, and we can calculate at what SNR each statistical criterion for detection (panel (iv)) is satisfied, for a given QNM. The bottom panel shows the detectable modes as a function of the expected optimal SNR of the $220$ mode, for a quasicircular, equal-mass event detected with ET.}
    \label{fig:flowchart}
\end{figure*}

Our task, then, is to investigate the impact of priors, quantifying the information gain on individual QNMs given a ringdown observation, and predicting the effect of varying the starting time and binary parameters as we consider ringdown signals with varying SNR. 
Previous analyses have been limited in their capacity to explore these directions, in large part due to practical reasons. The computational cost of performing data analysis for ringdown signals has in general restricted previous work to model comparison between models with a few QNMs to models with one or two more than this few. One challenge (though not the only one) that is particular to ringdown parameter estimation is that the inference is typically done in the time domain, where the noise autocovariance function is a dense matrix (see e.g.~\cite{Berti:2025hly}). 

In the present work, we circumvent most difficulties by framing ringdown excitation as a linear Gaussian process. This allows us to analytically write down the expected information gain from ringdown observations  and immediately glean insight into the detectability of different QNMs under different scenarios (i.e., with different initial conditions and when observed by different detectors). The analytic nature of our framework also allows us to relate different metrics for detectability in a straightforward manner, elucidating the connection between, e.g., a Bayes factor of a certain size and the mutual information of the observation.

The assumptions we introduce in order to be able to frame the process as linear and Gaussian are \emph{optimistic} in several senses. In the first place, to describe the ringdown as a linear process requires fixing the extrinsic parameters and QNM frequencies, i.e., the parameters which enter the signal in a nonlinear manner. In a realistic scenario, this translates to assuming that these parameters can be precisely measured from the pre-merger signal. Secondly, we model the ringdown as consisting of only QNMs. As a consequence, when we later quote the maximum number of detectable QNMs given a binary BH and some SNR, our results can be thought of as an upper bound; our analysis identifies the maximum number of detectable physical features in the ringdown signal that are composed of pure QNM content, when as much information as possible has been fixed by analysis of earlier portions of the signal. In any real data analysis scenario, where there is nonzero uncertainty in the estimation of the QNM frequencies and extrinsic parameters, as well as non-negligible noise and other nonmodal content in the ringdown, we should generally expect to find only as many or fewer modes than what we report in the present analysis (though there is some dependence on the prior choice, as we will discuss later). 

A schematic summary of our framework is provided in Fig.~\ref{fig:flowchart}. We present a pipeline which, provided any binary BH source and GW detector, outputs the list of QNMs that are expected to be detectable at a given SNR. The user is free to implement as much or as little prior knowledge on the QNM amplitudes as is desired, either choosing from our three provided options (see Sec.~\ref{sec:amp_prior}) or utilizing a different prior of their choosing. Similarly, we provide flexibility in the criteria used to determine detection. We define three different criteria, based on the mutual information gain, the expected leave-one-out Bayes factor, and the probability that the amplitude excludes zero with sufficient confidence, but our code allows the user to easily define new statistics. Our code is modular, open-source, and accessible online~\cite{mqnm:2026}. We envision this code as a first step before other ringdown analysis, which can set an informed prior expectation on which QNMs may be detectable for a given configuration.

In Sec.~\ref{sec:framework}, we present the theoretical framework and key assumptions behind our pipeline. We derive various detection criteria in Sec.~\ref{sec:criteria_theory}, the forms of which are analytic within our linear Gaussian framework. We present different prior choices for the QNM amplitudes in Sec.~\ref{sec:amp_prior}, our noise treatment in Sec.~\ref{sec:noise}, and a discussion of the effect of finite quality factors on the detectability of QNMs in Sec.~\ref{sec:quality_factors}. We present our results in Sec.~\ref{sec:results}, where we explore the number of detectable QNMs as a function of the binary BH parameters. We argue that there is a logarithmic scaling of the number of detectable modes with the SNR, and we present a fit for the number of detectable QNMs in terms of the binary parameters. We use our framework to predict the number of detectable QNMs in events seen by advanced and next-generation GW detectors in Sec.~\ref{sec:forecast}. We conclude in Sec.~\ref{sec:conclusions}.

\section{Theoretical Framework}\label{sec:framework}

The main question underlying BH spectroscopy is to detect QNMs from noisy data. Within GR, the problem is typically parametrized by a set of amplitudes $\{C_{\ell m n}\}$, the remnant mass $M_f$ and spin $\chi_f$, and the binary inclination $\iota$ and phase at merger $\varphi$. A ringdown waveform model based on a superposition of QNMs is linear in the amplitudes, and nonlinear in the remaining parameters. A natural simplification is thus to work with the linear problem only, i.e., we assume that the parameters which enter nonlinearly are known. The intuition is that for sufficiently loud events, the inspiral GW data alone is accurate enough to infer the remnant mass, spin, inclination, and phase at merger, $(M_f,\chi_f,\iota,\varphi)$, with very good accuracy. Once the remnant is fixed, every QNM frequency is known, and the ringdown becomes a superposition of known coefficients with unknown amplitudes. The problem reduces to linear algebra, and almost every quantity of interest has a simple, closed form. One can move further beyond this assumption by working with the Fisher approximation~\cite{Flanagan:1997sx,Berti:2005ys,Vallisneri:2007ev}. However, for reasons we discuss below, we do not expect the conclusions of this analysis -- which focus on very high SNR events -- to be very sensitive to this hypothesis. In any case, this is an optimistic scenario. A real analysis which infers simultaneously the amplitudes and the nonlinear remnant parameters will only resolve as many or fewer modes than we find here. 

\subsection{Linear Ringdown Model}

We use geometrical units and measure time in units of the detector-frame remnant mass, $M_f = (1+z) M_f^{\rm src}$. We shift the time axis, so that $t=0$ corresponds to the peak of the GW strain. The observed GW strain is given by 
\begin{equation}\label{eq:rd_waveform}    
    \begin{aligned}
            h_+ - ih_\times \approx & \frac{M}{D_L}\sum_{\ell m}\sum_{n=0}^\infty  \Bigl[C_{\ell m n} e^{-i\omega_{\ell m n}t} {}_{-2}S_{\ell m n}(\iota,\varphi) \\
            &-C'_{\ell m n} e^{-i\omega'_{\ell m n}t}{}_{-2}S'_{\ell m n}(\iota,\varphi)\Bigr] \, .
    \end{aligned}
\end{equation}
Above, $\omega_{\ell m n},C_{\ell m n}$ are the (complex) QNM frequencies and amplitudes defined at the peak, respectively; ${}_{-2}S_{\ell m n}$ are the spin-weighted spheroidal harmonics, and the primes denote the \emph{mirror} or counter-rotating modes, with frequencies $\omega'_{\ell m n}=-\bar{\omega}_{\ell -m n}$. We consider only binaries whose spins are (anti-)aligned with the orbital angular momentum. Reflection across the orbital plane then relates harmonics with $m<0$ to those with $m>0$ via $h_{\ell -m}=(-1)^\ell \bar{h}_{\ell m}$. For $m=0$, the mirror amplitude is $C'_{\ell 0 n} = (-1)^\ell \bar{C}_{\ell 0 n}$. Since QNMs are defined in terms of a spheroidal (rather than spherical) harmonic decomposition, each mode also leaks into the spherical harmonics of the same azimuthal number~\cite{Berti:2005gp,Berti:2014fga}. We use an approximate equality in Eq.~\eqref{eq:rd_waveform} since we omit known physical effects, such as tails~\cite{Price:1971fb,Price:1972pw,Leaver:1986gd,Andersson:1996cm,DeAmicis:2024not,Islam:2024vro,DeAmicis:2024eoy,Ma:2024hzq}, nonlinear harmonics~\cite{Cheung:2022rbm,Mitman:2022qdl,Bucciotti:2024jrv,Bucciotti:2024zyp,Bourg:2024jme,Redondo-Yuste:2023seq,Zhu:2024rej,Khera:2024bjs,Khera:2026rxn,Khera:2026lna}, dynamical evolution of the QNM amplitudes~\cite{DeAmicis:2025xuh,DeAmicis:2026wqd}, or the prompt response~\cite{Andersson:1996cm}. Some of these effects are expected to be negligible when the model is taken to be valid only after some time $t_0$ which is sufficiently large~\cite{Kuntz:2026crc}, while other effects, such as nonlinear harmonics or tails, remain present in the signal at late times, and we discuss them later. The complex strain~\eqref{eq:rd_waveform} is observed in our detectors as a linear combination of the two polarizations, depending on the antenna patterns $F_{+,\times}$, as
\begin{equation}\label{eq:detector}
    h_D(t) = F_+h_+(t) + F_\times h_\times(t) \, ,
\end{equation}
where $F_{+,\times}$ are implicitly functions of the right ascension, declination, and polarization angle, which we denote with $\alpha,\delta,\psi$, respectively. The antenna response also depends on whether the detector is an L-shaped interferometer (such as LIGO), or a $60^\circ$ triangle (ET-D and LISA). 
Let now $d\equiv \{d_k\} = \{d(t_k)\}$ be the vector that collects the detector data after the ringdown starting time $t_0>0$, stacking together multiple interferometers (ignoring the relative time delays, and the motion of the LISA constellation during the ringdown). We also collect the real and imaginary parts of the amplitudes $C_{\ell m n},C'_{\ell m n}$ in a single real vector $\theta_j$, with $j=1,\dots,2J$, where $J$ is the number of independent complex amplitudes. Then, Eqs.~\eqref{eq:rd_waveform} and \eqref{eq:detector} can be written as 
\begin{equation}\label{eq:model}
    d = G\theta + n \, , 
\end{equation}
where $n$ is the noise term, and each column of the design matrix $G$ is a damped sinusoid weighted by the spin-weighted spheroidal harmonics with the given source orientation, and by the antenna patterns. Thus, $G \equiv G(M_f,\chi_f,\iota,\varphi,\alpha,\delta,\psi;t_0)$.  The overall scale $M/D_L$ enters only through the loudness of the signal, which we parametrize below by the signal-to-noise ratio (SNR) of the $220$ mode, $\rho_{220}$. 

We now make three assumptions:
\begin{enumerate}
    \item \emph{The noise is Gaussian and stationary}. We let $n \sim \mathcal{N}(0, N)$, where the covariance $N$ is the Toeplitz matrix built from the autocovariance function (ACF) of each detector. We describe in detail how we construct this later, for the different detectors. 
    \item \emph{The amplitudes prior $p(\theta)$ is a zero-mean Gaussian}, i.e., $\theta\sim \mathcal{N}(0,P)$. The mean vanishes because the phase at merger is unknown. Hence, a Gaussian distribution is the distribution of maximal entropy, given only by the prior covariance $P$. Notice that our parameters are the (real and imaginary parts of the) amplitudes themselves  $\theta$, rather than $(|C_{\ell m n}|,\arg C_{\ell m n})$, which is often chosen instead. We will design the prior $P$ to encode the information we have about the excitation of the different harmonics from PN theory and from the QNM content of NR simulations. 
    \item \emph{The truth is drawn from the prior.} In order to provide analytical forecasts, we average over noise and over amplitudes drawn from this prior; or, equivalently, we assume that the model~\eqref{eq:model} with the Gaussian priors describes reality. This is a self-consistent Bayesian forecast. We show below that this is a very good approximation; NR waveforms are typical draws of this distribution. If anything, the results of this work are optimistic.  
\end{enumerate}

Under these assumptions, the posterior distribution for the amplitudes is also Gaussian, $\theta | d \sim \mathcal{N}(\mu,\Sigma)$, with mean and covariance given by 
\begin{align}
    \Sigma^{-1} =& P^{-1} + G^T N^{-1} G \, , \\
    \mu =& \Sigma G^T N^{-1} d \, .
\end{align}
Remarkably, the covariance does not depend on the data itself $d$. This is what makes an analytic forecast possible. The second term in $\Sigma^{-1}$ is just the Fisher information matrix. We can simplify more the form of the posterior by rescaling and rotating the variables in an appropriate way. First, let $\theta = P^{1/2} x$, so that $x\sim \mathcal{N}(0,\Id)$. Let $\tilde{G} = N^{-1/2} G P^{1/2}$ be the whitened design matrix. It will be very useful to decompose it as 
\begin{equation}\label{eq:SVD}
    \tilde{G} \equiv N^{-1/2}G P^{1/2} = U S W^T \, , \qquad S = \mathrm{diag}(s_1,\dots,s_{2J}) \, , 
\end{equation}
where $s_k$ are the singular values, and satisfy $s_1 \geq s_2 \geq \dots \geq 0$. We can further rotate the amplitudes along the principal components, $y = W^T x$, so 
\begin{equation}
    \hat{d}_k = s_k y_k + \epsilon_k  \, , \quad y_k,\epsilon_k \sim \mathcal{N}(0,\Id)\,,
\end{equation}
where $\hat{d}=U^T N^{-1/2}d$. One may think of the variables $\{y_k\}$ as the linear combinations of QNM amplitudes that the signal is most sensitive to; they are not too different from the orthogonal QNM basis constructed from a Gram-Schmidt procedure in~\cite{Morisaki:2025gyu, Suzuki:2026tir}. A key difference in this work is that the linear combinations $\{y_k\}$ are weighted by the prior distribution for the amplitudes. We will refer to each of these as a \emph{channel}. Each channel is an independent direction in amplitude space, which is observed with SNR $s_k$. Since the signal is diagonal, the variance of the posterior of each channel is straightforward, 
\begin{equation}\label{eq:channels}
    (y_k | \hat{d}) \sim \mathcal{N}\Bigl(\mu_k, \frac{1}{1+s_k^2}\Bigr) \, .
\end{equation}
The singular values $s_k$ are a direct diagnostic of how well the channel $y_k$ is measured by the data. Indeed, if $s_k \gg 1$, then the posterior distribution is narrow relative to the prior (recall that the $y_k$'s are whitened, so they have unit prior variance); equivalently, the information gained on the amplitude of that channel by measuring the data is large. On the other hand, if $s_k \ll 1$, then $p(y_k|\hat{d})\approx p(y_k)$, i.e., the data did not constrain that amplitude. This motivates thinking of the number of channels that can be learned from a given observation as directly related to the number of singular values $s_k$ of the design matrix $\tilde{G}$ that are sufficiently large. 

\subsection{Detectability Criteria}\label{sec:criteria_theory}

There are multiple criteria for deciding whether the data contains a given QNM or not (see e.g.~\cite{Pitte:2026hfa}). Since the goal of our analysis is to forecast how many modes are detectable, we must discuss different definitions of ``detectability'' and analyze their differences. We shall see that all the definitions we consider are essentially equivalent for signals with sufficiently high SNR. Although we consider three different criteria, we do not argue that this is an exhaustive list. In fact, arguably the statistics considered here are limited by what can be computed analytically based on the linear Gaussian model. 

Let $X$ denote a certain QNM. We want to ask whether it has been measured in the data or not. As opposed to other existing analyses, we always include \emph{all} possible QNMs in the model, and every question about a mode (say $X$) concerns its amplitude $C_X$ with every other amplitude integrated out. All our priors give each QNM amplitude a circular distribution $C_X \sim \mathcal{CN}(0,\sigma_X^2 \Id)$. The posterior is given by $C_X | d \sim \mathcal{CN}(\hat{C}_X, \Sigma_X)$, where the $2\times 2$ covariance $\Sigma_X$ is not necessarily diagonal. Let $\delta_{1,2}$ be the principal errors, normalized so that 
\begin{equation}
    \mathrm{eig}(\Sigma_X) = \frac{1}{2}\{\delta^2_1,\delta^2_2\} \, , 
\end{equation}
and $\hat{C}_{1,2}$ the projection of $\hat{C}_X$ along those directions. The ratio $\sigma^2_X / \delta^2_j$ (which is always greater than one) measures how much observing the data shrinks the amplitude of mode $X$ along the $j$-th direction. We emphasize again that the errors do not depend on the data $d$; only the estimate $\hat{C}_X$ does. Finally, we will denote by $\mathbb{E}_d[\cdot]$ the average over realizations of the data~\eqref{eq:model}, i.e., over the noise and over amplitudes drawn from the prior, which corresponds to assumption (3) above. By averaging over individual data realizations we can write statistics which do not depend on a particular sample. The law of total variance fixes 
\begin{equation}\label{eq:exp_cj}
    \mathbb{E}_d[\hat{C}_j^2] = \frac{\sigma_X^2-\delta_j^2}{2} \, .
\end{equation}
It is convenient to introduce the strength of the data of mode $X$ in its \emph{marginal SNR} $\rho_X$. We define this as the expected value of the optimal SNR, when mode $X$ is the only mode present in the signal, $\rho_X=\mathbb{E}\langle h_X|h_X\rangle$, where the marginal signal is $h_X = G_X \theta_X$. A straightforward calculation shows that this is equivalent to
\begin{equation}\label{eq:marginal_snr}
    \rho^2_X = \sum_{j=1}^2 \Bigl(\frac{\sigma^2_X}{\delta_j^2}-1\Bigr) \, .
\end{equation}
This measures the expected optimal SNR of mode $X$ in the model. Since the model is linear, everything scales with the SNR of a given mode, so we will report all of our results in terms of the marginal SNR of the $220$ mode, $\rho_{220}$. 

\emph{Information Gain.} The first question we can ask is how much information was gained about the amplitudes $C_X$ by measuring the data $d$.
The answer to this question is given by the mutual information, $I(C_X;d) = S(C_X)-S(C_X|d)$, which is the difference in the entropy between the prior and posterior distributions. The mutual information is the expected value of the Kullback-Leibler (KL) divergence, 
\begin{equation}
    \begin{aligned}
        I(C_X;d) =& \mathbb{E}_d \Bigl[D_{\rm KL}\Bigl(p(C_X|d) \, || \, p(C_X)\Bigr)\Bigr] \, , \\
        D_{\rm KL}(q \, || \, p) =& \int dY \,  q(Y) \ln\frac{q(Y)}{p(Y)} \geq 0  \, .
    \end{aligned}
\end{equation}
The entropy of a Gaussian distribution in $2$ dimensions with covariance $\Sigma$ is just $2^{-1}\ln \det (2\pi e \Sigma)$. Plugging this formula into the known distributions for the prior and posterior of $C_X$, we get 
\begin{equation}
    I(C_X;d) = \frac{1}{2}\Bigl(\log_2\frac{\sigma_X^2}{\delta_1^2} + \log_2\frac{\sigma_X^2}{\delta_2^2}\Bigr) \, .
\end{equation}
The above equation is measured in bits, and it can be interpreted as the logarithm of the ratio between the areas of the prior and posterior ellipses. Since each amplitude is a complex number, a reasonable criterion is that the information gain is at least $2$ bits, i.e., the area of the error ellipse shrinks by a factor of four (for a circular posterior, the uncertainty in $C_X$ is halved in both directions). This sets our first detection criterion:
\begin{equation}\label{eq:info_criteria}
    \text{Information Criterion:} \qquad I(C_X;d) \geq 2 \,  \mathrm{bits.} 
\end{equation}

\emph{Bayes Factor.} Often the best way to discern whether a mode is present in the data or not is to contrast two hypotheses: one where the mode is included in the model, and one where it is not. We do this here. Let $H_1$ be the hypothesis that mode $X$ is in the data, and let $H_0$ be the null hypothesis, which has the same prior for every other mode, but sets $C_X=0$. Since only the mode $X$ is left out of the full model, we refer to this as the leave-one-out (LOO) Bayes factor. By construction, these hypotheses are nested, i.e., $p(Y|H_0) = p(Y | H_1, C_X=0)$ for any random variable $Y$. Thus, the Bayes factor is just the Savage-Dickey density ratio
\begin{equation}
    \mathcal{B}_X = \frac{p(C_X=0 | H_1)}{p(C_X=0|d, H_1)} \, .
\end{equation}
We can compute each of these probability densities
\begin{equation}
    \begin{aligned}
        p(C_X=0|H_1) =& \frac{1}{\pi \sigma_X^2} \, , \\
        p(C_X=0|d,H_1) =& \frac{1}{\pi \delta_1\delta_2}\exp\Bigl(-\sum_{j=1}^2 \frac{\hat{C}_j^2}{\delta_j^2}\Bigr) \, .
    \end{aligned}
\end{equation}
Hence, the Bayes factor is just 
\begin{equation}\label{eq:lnB}
    \ln \mathcal{B}_X = \sum_{j=1}^2 \Bigl(\frac{\hat{C}_j^2}{\delta_j^2} - \frac{1}{2}\ln \frac{\sigma^2_X}{\delta_j^2}\Bigr) \, .
\end{equation}
The above equation can be interpreted as a first term which measures the evidence for the mode being present, and a second term that carries the Occam penalty, and that is precisely the mutual information. The Bayes factor depends on the data realization through $\hat{C}_j$. Averaging over data samples with~\eqref{eq:exp_cj} yields
\begin{equation}
    \mathbb{E}_d [\ln \mathcal{B}_X] = \frac{1}{2}\sum_{j=1}^2\Bigl(\frac{\sigma_X^2}{\delta_j^2}-\ln \frac{\sigma_X^2}{\delta_j^2}\Bigr)-1 \, . 
\end{equation}
We decide to set a threshold for detectability based on a posterior probability of $95\%$ that the mode is present in a typical event (i.e., after averaging over $d$):
\begin{equation}\label{eq:bayes_criteria}
    \text{Bayes Criterion:} \quad \mathbb{E}_d[\ln \mathcal{B}_X] \geq 3 \, .
\end{equation}
This is our fiducial criterion, and we use it throughout unless stated otherwise. 

\emph{Non-zero Amplitude.} A final criterion which has often been employed in different ways is to study whether the posterior distribution excludes zero with a certain credibility. This must be done with care, as the density of $|C_X|$ vanishes at zero for every Gaussian. Understanding the posterior as a complex Gaussian, we can easily compute the Mahalanobis radius of the credible ellipse through $0$, 
\begin{equation}
    r_0^2 = 2\Bigl(\frac{\hat{C}_1^2}{\delta_1^2}+\frac{\hat{C}_2^2}{\delta_2^2}\Bigr) \, .
\end{equation}
The credibility at which the data excludes $C_X=0$ is the posterior probability inside the ellipse of radius $r_0$, i.e., 
\begin{equation}
    p_X = 1-\exp\Bigl(-\sum_{j=1}^2 \frac{\hat{C}_j^2}{\delta_j^2}\Bigr) \, .
\end{equation}
Once again this depends on the exact data realization. We want to estimate how likely it is that the amplitude excludes $0$ at $3\sigma$ credibility, which is just $p_X > 0.9973$. We can compute this probability directly: 
\begin{equation}
    \begin{aligned}
        P_d&[p_X > 0.9973] = \int dd \, p(d) \Theta(p_X-0.9973) \\
        =& \int  \prod_{j=1}^2  d\hat{C}_j\frac{\exp\Bigl[-\hat{C}_j^2/(\sigma_X^2-\delta_j^2)\Bigr]}{\sqrt{\pi(\sigma_X^2-\delta_j^2)}} \Theta\Bigl(\sum_{j=1}^2 \frac{\hat{C}_j^2}{\delta_j^2} - 5.9\Bigr) \, .
    \end{aligned}
\end{equation}
Because this is integrated over $\hat{C}_j$, it no longer depends directly on the data $d$. We can compute this integral (in polar coordinates, it simplifies to a one-dimensional integral, since the radial integral becomes trivial), and claim that a QNM is detectable when the probability that its posterior amplitude excludes $0$ at the $3\sigma$ level is greater than $1/2$:
\begin{equation}\label{eq:amplitude_criteria}
    \text{Amplitude Criterion:} \quad P_d[p_X > 0.9973] \geq 1/2 \, .
\end{equation}

\emph{Relation between the Criteria.} Let us assume for a moment that the posterior ellipse is round, $\delta_1=\delta_2$. Then, every criterion depends only on the marginal SNR~\eqref{eq:marginal_snr} $\rho_X$, with the result that
\begin{equation}
    \begin{aligned}
        I =& \log_2(1+\rho^2_X/2) \, , \\
        \mathbb{E}_d[\ln\mathcal{B}_X] =& \frac{\rho^2_X}{2}-\ln(1+\rho^2_X/2) \, , \\
        P_d[p_X>0.9973] =& \exp(-11.8/\rho^2_X) \, .
    \end{aligned}
\end{equation}
The criteria are met when $\rho_X \geq \{ 2.45, 3.08, 4.13\}$, respectively. This justifies choosing the Bayes criterion as the fiducial criterion, as it lies in between the two other choices. We examine this in Appendix~\ref{app:criteria}, finding that the differences between the criteria are small, in rough agreement with this estimate. 

\emph{Channel Count.} A possibly more radical approach is to give up detecting individual QNMs, but rather attempt to detect the linear combinations of QNMs that the data prefers; in essence, to not detect QNMs but rather the principal components of the ringdown, as learned by the data, i.e., the channels $y_k$. Based on the discussion above, we can count how many channels, rather than how many QNMs, the data knows about. Since each channel is a linear combination of (all) QNMs, we will always measure as many or more channels than QNMs under any of the criteria above. This can be informative, though: it has been argued before~\cite{Coleman:2025ipc} that while overtones may not be resolvable individually, certain combinations of them could be. Therefore, in some places we will also report the number of measured channel pairs; we will use the criterion in Eq.~\eqref{eq:bayes_criteria} when reporting detectable channels. We illustrate how the detected channels are decomposed onto individual QNM amplitudes in Sec.~\ref{sec:channels}.

\subsection{The Amplitude Prior}\label{sec:amp_prior}

The discussion above shows that we can estimate the number of modes that are detectable for a given spectrum of QNMs and extrinsic observation parameters (the matrix $G$), a certain detector noise ($N$), and an amplitude prior $P$. Out of these, the amplitude prior is the matrix whose construction is most delicate. Ringdown analyses typically assume flat priors (uniform or log-uniform in amplitudes, and uniform in the phases) for a handful of modes that are already expected to be present in the signal. When inferring hundreds of modes, many of which may not carry much significance, this would be a bad choice. Indeed, the geometry of a binary BH merger suppresses higher harmonics, or modes with $m \neq \ell$ (for equal masses and spins). We therefore need a prior that knows this hierarchy of excitations, but remains coarse and uninformative about other details, leaving room for the data to be informative. Notice that the need for informative priors for the ringdown has been discussed previously, see e.g.~\cite{CalderonBustillo:2020rmh}. 

Our code provides presets for three different priors, which we dub \emph{PN} (post-newtonian), \emph{PS} (short-hand for Penn State, based on~\cite{Borhanian:2019kxt, Caceres-Barbosa:2025lhr}), and \emph{jaxqualin} (based on~\cite{Cheung:2023vki}). Moreover, our framework allows to easily change the prior, and we hope the community will explore further choices. The three priors share a common structure, which we describe below. The prior, in all cases, depends only on the mass ratio $q=m_1/m_2$ and the aligned spins $\chi_1,\chi_2$. For simplicity, we let all amplitudes be independent, zero-mean, circular complex Gaussians referenced at the peak
\begin{equation}
    C_{\ell m n}\sim \mathcal{CN}(0,\sigma^2_{\ell m n}\Id) \, ,
\end{equation}
so the prior $P$ is diagonal. We use the $220$ mode to set an overall scale. Following the NR-based model of Ref.~\cite{Cheung:2023vki}, we let
\begin{equation}
    \sigma_{220} = 4\nu(0.832+0.278\chi_f) \, , 
\end{equation}
with $\nu$ the symmetric mass ratio and $\chi_f$ the remnant spin. However, this just sets the scale, and below we will quote all our results based on the expected SNR of the $220$ mode alone, $\rho_{220}$, in the window $t\in[10,100]M_f$. All of the remaining variances $\sigma_{\ell m n}$ are relative to $\sigma_{220}$, such that the loudness of the $220$ mode just factors out, and it provides an estimate of the ringdown SNR of the signal. 

For the fundamental modes with $m > 0$, we fix their width proportional to the ratio $R_{\ell m}$ between the excitation of the $(\ell,m)$ harmonic and the $(2,2)$ harmonic,
\begin{equation}\label{eq:prior_fundamentals}
    \begin{aligned}
    \sigma_{\ell m 0} =& f R_{\ell m} \sigma_{220} \,\ , \qquad R_{22} = 1 \, ,
    \end{aligned}
\end{equation}
where $f_{\ell m}$ is a factor of order one. The overtones, mirror modes, and axisymmetric modes are built from the fundamental modes in the same way for every choice of $R_{\ell m}$, which we describe below. We first explain the three choices for our prior presets:

\emph{PN ratio.} The relative excitation of harmonics is largely set by the two-body dynamics before the merger, which is predicted with good accuracy by PN theory. This prior takes $R_{\ell m}$ to be precisely the PN amplitude of the $\ell m$ harmonic relative to the quadrupole $22$ mode, evaluated at the peak, with a single free coefficient $f=f_{\ell m}$ which is later fixed by comparing against NR. Therefore, 
\begin{equation}\label{eq:PN_ratio}
    \begin{aligned}
        R_{\ell m}^{\rm PN} =& \frac{A_{\ell m}}{A_{22}} \, , \\
        A_{\ell m}=& N_{\ell m} v^{\ell + \epsilon}\Bigl[c^2_{\ell + \epsilon}e^{2k_{\ell m}v^2}+s^2_{\ell m}v^{2p_{\ell m}}\Bigr]^{1/2} \, .
    \end{aligned}
\end{equation}
Above, $\epsilon=0,1$ is the parity of $\ell+m$, which separates mass-type multipoles ($\epsilon=0$) from current-type multipoles ($\epsilon=1$). The Newtonian amplitude is determined by the number $N_{\ell m}$, the mass factor $c_\ell = (m_2/M)^{\ell-1} + (-1)^\ell (m_1/M)^{\ell-1}$, and the orbital velocity $v$~\cite{Damour:2008gu}. On top of this, we include the (resummed) 1PN coefficient $k_{\ell m}$ from~\cite{Blanchet:2013haa}, and the leading order spin-orbit coupling $s_{\ell m}v^{p_{\ell m}}$, extracted from~\cite{Henry:2022dzx}. This enters at $0.5$PN order ($p_{\ell m}=1$) for current-type multipoles and at $1.5$PN ($p_{\ell m}=3$) for mass-type multipoles. We evaluate this at the peak velocity $v^3=M \omega_{22}^{\rm peak}/2$, where the peak quadrupolar frequency is obtained from Appendix A3 of Ref.~\cite{Bohe:2016gbl}. The coefficients $k_{\ell m}$ and $s_{\ell m}$ are summarized in Table~\ref{tab:pn} of Appendix~\ref{app:prior}.

The PN ratio~\eqref{eq:PN_ratio} captures two key effects. First, each order in $\ell$ is suppressed relative to lower orders, by roughly one power of $v$. Second, harmonics with odd $m$ vanish for equal masses and spins. These are leading-order geometric effects, but they more or less govern the hierarchy of QNM amplitudes. We note that we add the 1PN correction and the spin corrections in quadrature, rather than adding them directly, to avoid unwanted cancellations. Including higher order PN effects makes the agreement with the NR-extracted QNM amplitudes worse. For our purposes, this order of accuracy is sufficient. The factor $f$ is fitted to the fundamental amplitudes extracted in~\cite{Cheung:2023vki} for the $21,32,33,43,44,55,$ and $66$ harmonics. We find $f \approx 1.54$, so we adopt $f=1.5$ in the code. The median NR amplitude of each of these harmonics always lies within $[0.5,2]\times R_{\ell m}^{\rm PN} \sigma_{220}$, so the PN ratio predicts the size of each harmonic within a factor of $2$. Our prior is intended to set up an expectation of the order of magnitude of the excitation of each multipole, not to overdetermine it: if our priors are too narrow, it is not possible to learn much from the data. 

\emph{PS ratio.} This prior is based on Refs.~\cite{Borhanian:2019kxt, Caceres-Barbosa:2025lhr}. We keep the leading-order structure of PN amplitudes, but instead of keeping powers of the velocity, we fit some coefficients to NR:
\begin{equation}
    R_{\ell m}^{\rm PS} = \Bigl[a^2_{\ell m}c^2_{\ell+\epsilon} + b^2_{\ell m} s^2_{\ell m}\Bigr]^{1/2} \, .
    \label{eq:PS_ratio}
\end{equation}
For the odd-$m$ harmonics with no known spin-orbit term we take $s_{\ell m}=\Sigma$, so that they vanish for equal masses and equal spins. The coefficients $a_{\ell m},b_{\ell m}$, and the factor $f_{\ell m}$ for each harmonic are fitted to the peak amplitude ratio $|h_{\ell m}/h_{22}|$ from $548$ aligned-spin SXS simulations. We hold out a fraction of the simulations as a test set, and then keep the PS ratio~\eqref{eq:PS_ratio} for every harmonic where it outperforms the PN ratio~\eqref{eq:PN_ratio}. This is the case for all harmonics with $\ell \leq 7$ and $m>0$, with a single exception: the $41$ harmonic. 

\emph{Jaxqualin ratio.} Finally, our third preset takes the amplitudes themselves from the polynomial fits of the QNM amplitudes performed on SXS simulations in Ref.~\cite{Cheung:2023vki}. Those fits only exist for a limited number of fundamental modes: $220, 221, 210, 211, 330, 331, 320, 440,$ and $550$. There is no additional free factor in this case. All other modes take their widths from the PN ratio. This choice encodes the most knowledge of NR, and therefore it is the least conservative one. 

\emph{Overtones.} The excitation of overtones is a subject of continued debate~\cite{Buonanno:2006ui,London:2014cma,Baibhav:2017jhs,Giesler:2019uxc,Bhagwat:2019dtm,Forteza:2021wfq,Oshita:2021iyn,Cheung:2023vki,Baibhav:2023clw,Zhu:2023mzv,Giesler:2024hcr,Mitman:2025hgy}. 
Numerical relativity (NR) fits indicate that overtones are generally excited with larger amplitudes (up to one or two orders of magnitude larger) than the fundamental modes, and that they follow the same geometric excitation as the fundamental modes~\cite{Giesler:2024hcr,Coleman:2025ipc}. This is supported by the behavior of the geometric QNM excitation factors~\cite{Berti:2006wq,Oshita:2021iyn}. We do not attempt to resolve this issue here, and for the PN and PS priors (and for those overtones without a fit in the \emph{jaxqualin} prior) we adopt a rather agnostic prior
\begin{equation}
    \sigma_{\ell m n} = e_{\rm OT} \frac{A_{\ell m}}{A_{22}}\sigma_{220} \, , \qquad n\geq 1 \, ,
\end{equation}
where $e_{\rm OT}=5,10,20$ is a tunable parameter in our analysis, and we take $e_{\rm OT}=10$ as fiducial value. Increasing $e_{\rm OT}$ further across the board would lead to an overestimation of the $n=1$ overtone compared to what is observed in NR simulations, where the first overtone can be extracted reliably and consistently. This model could be further refined by providing an overtone-number dependent scale $e_{\rm OT}(n)$, but we leave such extensions for further developments. 

\emph{Mirror and axisymmetric modes.} Finally, we specify the prior for the mirror modes and for the $m=0$ modes. This is the same for all three presets. Mirror or counter-rotating modes are suppressed when the binary corotates with the remnant, and enhanced for unequal masses and anti-aligned spins~\cite{Barausse:2011kb}. Following the order-of-magnitude estimates from~\cite{Cheung:2023vki}, we fix the width of the mirror mode as a fraction of the width of its prograde partner
\begin{equation}
    \frac{\sigma'_{\ell m n}}{\sigma_{\ell m n}} = \frac{10^{-4}}{(4\nu)^2} 10^{-2\chi_+} \, , \qquad \chi_+ = (m_1\chi_1+m_2\chi_2)/M \, .
\end{equation}
Similarly, we estimate that the $m=0$ mode is suppressed compared to the largest fundamental mode within each $\ell$-sector, so we set 
\begin{equation}
    \sigma_{\ell 0 n} = 0.05 \max_{m\neq 0}\sigma_{\ell m n} \, .
\end{equation}
This completes the construction of the prior. We show how well QNM amplitudes fitted from NR are represented by the prior choices in Appendix~\ref{app:prior}.

\begin{figure}
    \centering
    \includegraphics[width=\linewidth]{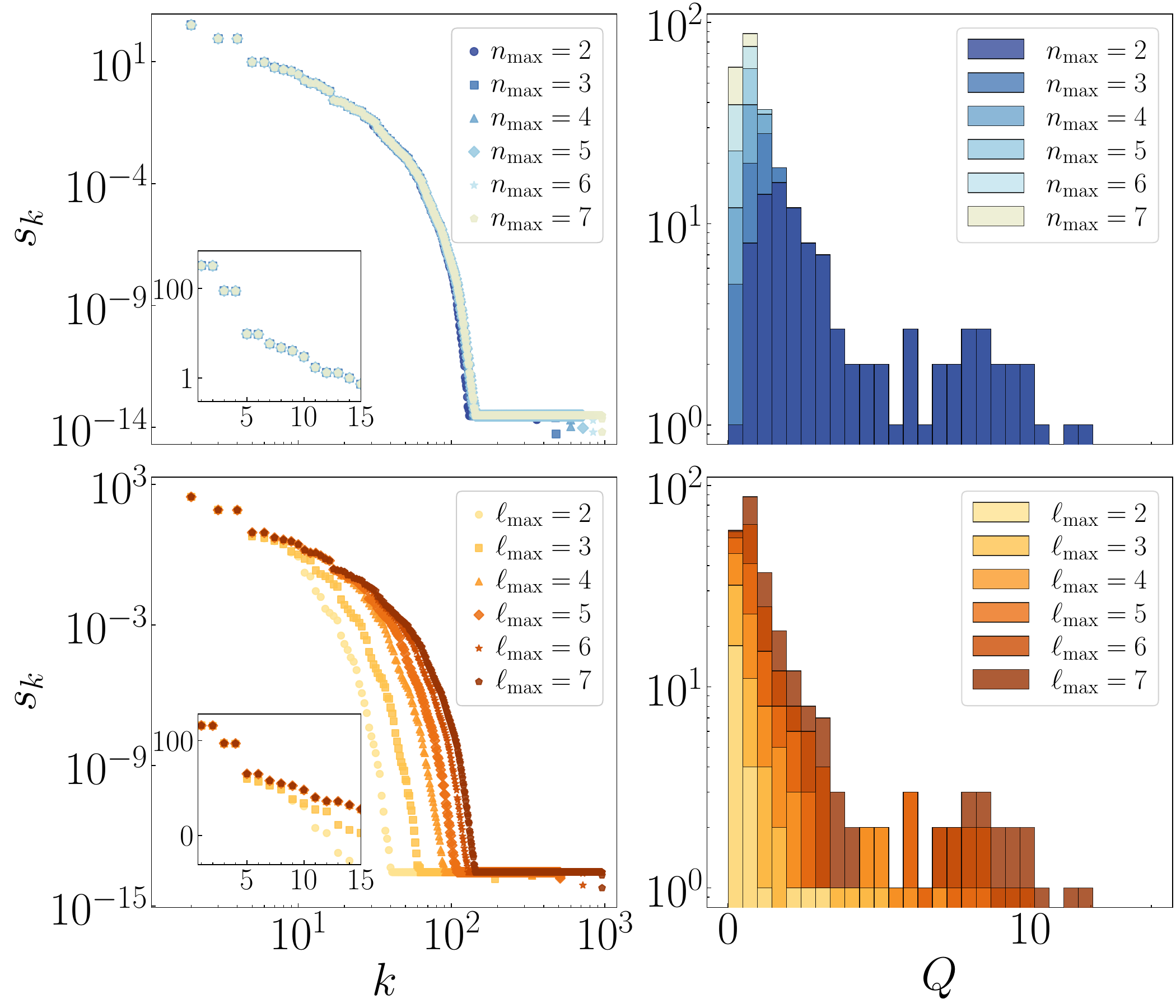}
    \caption{Impact of QNM quality factors ($Q$) on the number of detectable modes. High overtones with $n\geq3$ decay so quickly (i.e., have such low $Q$) that they are not detectable; the sequence of singular values of the design matrix in Eq.~\eqref{eq:SVD} is effectively the same whether or not one includes the third, fourth, or higher overtones in each harmonic (top left panel). In contrast, the singular values change significantly when one includes QNMs in higher harmonics (bottom left panel). The intuition behind this is provided in the right column. There we show that as one adds QNMs with higher $n$ values, one is only adding modes with smaller $Q$, which decay too quickly to be detectable. In contrast, adding modes with higher $\ell$ adds some long-living QNMs (higher $Q$), ultimately allowing for a greater number of detectable modes at a fixed SNR. 
    }
    \label{fig:quality_factors}
\end{figure}

\subsection{The Noise Model}\label{sec:noise}

The noise covariance $N$ depends on the sensitivity of the different GW detectors and networks that we consider. For next-generation detectors, we begin with the power spectral density (PSD) curves cited and used in the \texttt{GWFAST} code~\cite{Iacovelli:2022bbs,Iacovelli:2022mbg}. Specifically, we take the sensitivity curve from Ref.~\cite{KAGRA:2013rdx}, which can be accessed at~\cite{LVK:noise}. For simplicity, we take the two LIGO detectors to be co-located; this can be generalized in future work. For Einstein Telescope (ET), we assume a triangular configuration and take the public ET-D noise curve from~\cite{ET:noise}. For Cosmic Explorer (CE), we consider both the 20\,km and a 40\,km configurations from Ref.~\cite{Srivastava:2022slt}, which can be accessed at~\cite{CE:noise}. For LISA, we take the analytic (approximate) PSD of the A and E channels from Ref.~\cite{Robson:2018ifk}, including a four-year foreground from galactic binaries. 

Given a particular PSD, we then obtain the noise in the time domain to construct $N$ following Ref.~\cite{Isi:2021iql}. The cyclic ACF is first obtained as the inverse Fourier transform of the PSD. We then truncate to the segment of interest to obtain the necessary acyclic ACF for the ringdown portion of the signal alone. The matrix $N$ is then simply given by the Toeplitz matrix constructed from the truncated ACF.

\subsection{The QNM Spectrum}\label{sec:quality_factors}

A priori, our model~\eqref{eq:model} contains an arbitrarily large number of QNMs, because a BH rings with an infinite number of modes. Since our results are analytic, we can afford to include a very large number of modes $J$, much larger than the number of modes which we expect to be detectable ($J \gg N_{\rm det}$). However, for practical purposes we set up cut-offs in the maximum values of $\ell,n$ that we consider. We include all the modes with $2\leq \ell \leq 7$, $0\leq m\leq \ell$, and $0\leq n\leq 7$, and all the mirror modes for $m \neq 0$. This gives a total of $J=480$ QNMs in the model, which is significantly more than any detector will resolve. We will also illustrate below how there is no appreciable loss of information in not including modes with $\ell,n>7$. 

\begin{figure*}
    \centering
    \includegraphics[width=\linewidth]{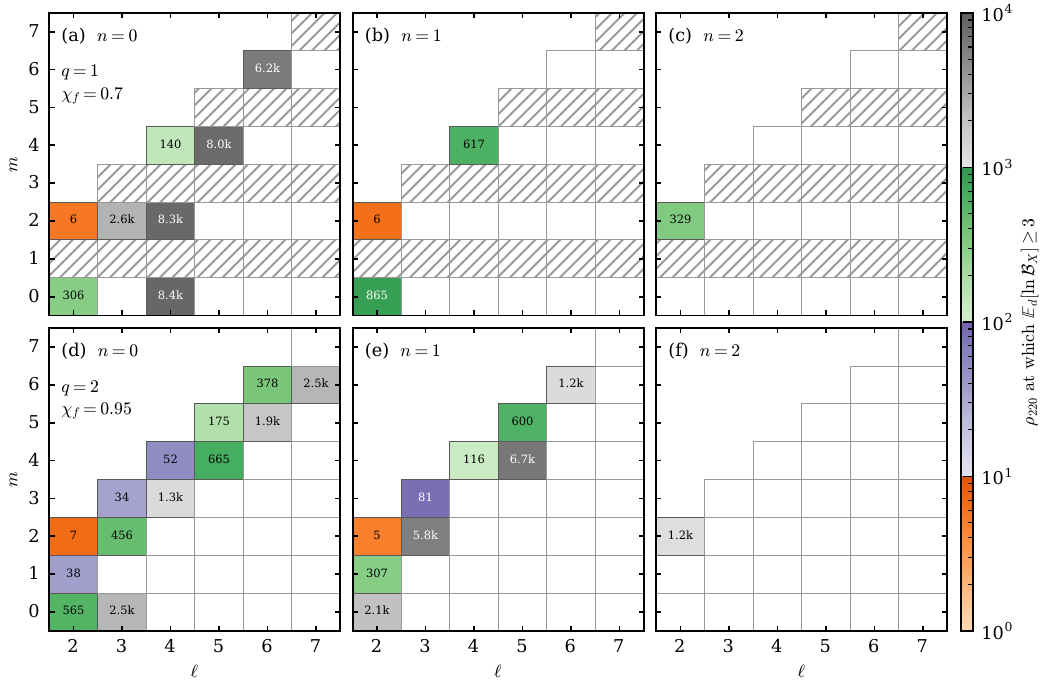}
    \caption{Which modes are detected, according to the Bayes criterion~\eqref{eq:bayes_criteria}, as a function of the $220$ SNR. Each row shows a given binary configuration (equal mass, moderately spinning in the top row; unequal mass and large remnant spin in the bottom row), and the detectability of the fundamental mode (left column), first overtone (central column), and second overtone (right column). Each square denotes a specific $\ell m$ mode; the mode becomes colored once it becomes detectable at some SNR, and the color denotes the SNR at which it becomes detectable. Ground-based detectors are not expected to detect signals with SNR at or above the gray regime.
    }
    \label{fig:detected_modes}
\end{figure*}
The matrix $G$ depends most importantly on the QNM frequencies of these modes. The fact that the quality factors are so poor is intimately related with the sharp decay of the singular values of $G$, which then propagates to make the singular values of the design matrix $\tilde{G}$ decay rapidly, ultimately setting a fundamental limit on how many QNMs are detectable. We illustrate this in Fig.~\ref{fig:quality_factors}. In the left column, we show the singular values, $s_k$, obtained from the decomposition in Eq.~\eqref{eq:SVD} for a GW250114-like event observed with ET. In the top panel, we show the $s_k$ found in six different runs, where we include QNMs up to a different overtone number ($n_{\rm max}$) each time. We see that, somewhat surprisingly, the sequence of the $s_k$ appear about the same in each case. Some small discernible difference between $n_{\rm max}=2$ and higher $n_{\rm max} \geq 3$ is finally visible once the $s_k$ have decayed below $\sim10^{-6}$; this would require detecting roughly 70 or more channels, which is only possible at unrealistic SNRs, far above what can be achieved even with LISA. In other words, the data analysis is largely insensitive to the fact that $n \geq3$ modes exist in the data~\footnote{Our analysis starts at $t_0=10M_f$ after the peak; therefore the high overtones have decayed significantly.}. The situation is notably different if we vary $\ell_{\rm max}$ instead, as shown in the bottom left panel of Fig.~\ref{fig:quality_factors}. In this case, the sequence of $s_k$ is discernibly distinct whether we include $\ell\geq3$ modes, or even whether we include $\ell\geq4$ modes. That is, the data analysis is certainly sensitive to the existence of higher harmonics. We note that the difference is exaggerated for binaries with larger mass ratios and spins (for which the excitation of higher harmonics is generally more pronounced) compared to GW250114.

The reason for the difference between varying $n_{\rm max}$ and $\ell_{\rm max}$ can be gleaned from the right column of Fig.~\ref{fig:quality_factors}. There we show the distribution of quality factors $Q=0.5\, \omega_{\ell m n,{\rm r}}/\omega_{\ell m n,{\rm i}}$ for the different sets of included QNMs (i.e., varying $n_{\rm max}$ and $\ell_{\rm max}$), where $\omega_{\ell m n,{\rm r(i)}}$ is the real (imaginary) part of the QNM. We see that as we include additional modes with higher $n$, we are only adding modes with lower $Q$, to which we are effectively insensitive. In contrast, modes with higher $\ell$ sometimes have smaller $Q$ and sometimes larger $Q$, leaving open the possibility of obtaining more detectable QNMs.  

\section{Results}\label{sec:results}

Having established our framework and methodology, we now turn to our main results. We first present the QNMs our analysis deems to be detectable at different SNRs, and how our results depend on the binary parameters (Sec.~\ref{sec:detection}). Then we discuss the scaling of the number of detectable QNMs with the SNR (Sec.~\ref{sec:snr_and_t0}) and their reconstruction from the principal directions (Sec.~\ref{sec:channels}). Finally, we make predictions for the number of detectable QNMs in binary BH populations observed by next-generation detectors (Sec.~\ref{sec:forecast}). Unless stated otherwise, we use the PN prior with $e_{\rm OT}=10$, the ET-D sensitivity, $\iota=0.78$, and $t_0=10M_f$.  In Appendix~\ref{app:criteria} we illustrate relations between the different detection criteria introduced in Sec.~\ref{sec:criteria_theory}. In Appendix~\ref{app:compare_NR} we validate our findings against NR data. 

\subsection{Detectable QNMs given a set of binary parameters}\label{sec:detection}

In Fig.~\ref{fig:detected_modes}, we plot the minimum SNR required to detect each of the QNMs in our model. We only show modes with $n \leq 2$, since no higher overtone can be detected for $\rho_{220} \leq 10^4$. In this plot, we take ``detection'' to mean $\quad \mathbb{E}_d[\ln \mathcal{B}_X] \geq 3 \,,$ as in Eq.~\eqref{eq:bayes_criteria}. The analysis is performed at $t=10M_f$, with ET sensitivity (though we note that the results are mostly insensitive to the detector, and depend only on the SNR). 

In the top row, we show results for equal-mass, moderately spinning events with remnant spin $\chi_f=0.7$. These parameters describe the vast majority of binary BH events observed by the LVK so far, including the very first event (GW150914) and the loudest event to date (GW250114). The left panel shows the $n=0$ fundamental modes that are detectable at different SNR. In the middle panel, we show the $n=1$ overtones that are potentially detectable, and the right panel shows the SNR required to observe $n=2$ overtones. In each panel, the absence of the odd-$m$ modes in this equal-mass limit is immediately evident. For this class of events, only the $220$ and $221$ modes are detectable at current SNR $\rho_{220}\lesssim50$. The next detectable mode is found to be the $440$ mode at $\rho_{220}=141$. Beyond these, the $200$ and the $222$ follow, at $\rho_{220} \sim 300$, within reach of 3G detectors for the loudest events. Other modes, such as the $441$, $201$, and $320$ mode, require even louder signals.

In the bottom row, we present results for an unequal-mass binary with large remnant spin ($\chi_f=0.95)$. Since the masses are unequal, the odd-$m$ modes are no longer absent. The highly-spinning remnant moreover boosts the quality factors of the QNMs, such that several more modes are found to be detectable. Binaries with SNR $\rho_{220} \approx 50$ could have observable $220,\,221,\,210,\,330$, and possibly $440$ modes. Next-generation detectors could potentially see up to $10$ more modes, including additional overtones. 

\begin{figure}
    \centering
    \includegraphics[width=\linewidth]{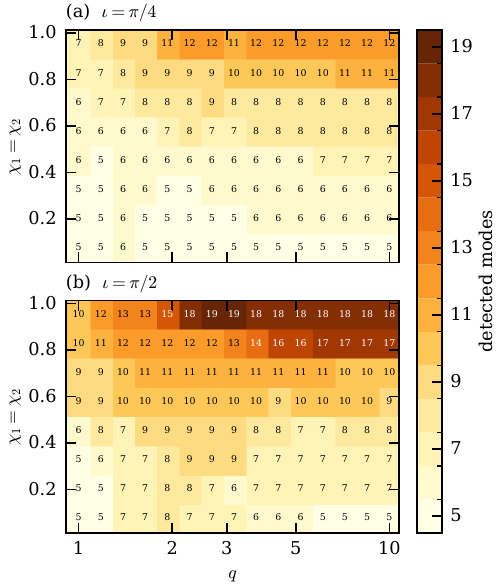}
    \caption{Dependence of the number of detectable QNMs (color scale; darker colors indicate more QNMs are detectable) on the binary mass ratio $q$ and individual spins $\chi_1=\chi_2$, for two different values of the inclination: $\iota=\pi/4$ (top) and $\iota=\pi/2$ (bottom).
    We consider detections with ET at a ringdown start time $t_0=10M_f$ and $\rho_{220}=500$. More modes are clearly visible for more edge-on binaries, where higher modes are excited to a greater extent.
    }
    \label{fig:parameters}
\end{figure}

Figure~\ref{fig:detected_modes} provides a sense of the dependence of QNM detectability on the parameters of the initial binary. One parameter dependence that is not immediately evident in this plot is that of the inclination, which significantly impacts the strength of higher angular harmonics with respect to the $(\ell,m)=(2,2)$ dominant one. To further elucidate the dependence on binary parameters, in Fig.~\ref{fig:parameters} we plot the number of detectable modes as a function of $q$, spins, and inclination at fixed $\rho_{220}=500$. Here we see that even at such high SNR, there is a ``small'' number of QNMs that are found to be detectable. For moderate spins and mass ratios less than $q\sim 1.5$, only $5-6$ modes are detectable. The spin has a larger effect than the mass ratio, and the most promising binaries for detecting a large number of QNMs are unequal-mass, highly spinning binaries observed edge-on. 

\begin{figure*}
    \centering
    \includegraphics[width=\linewidth]{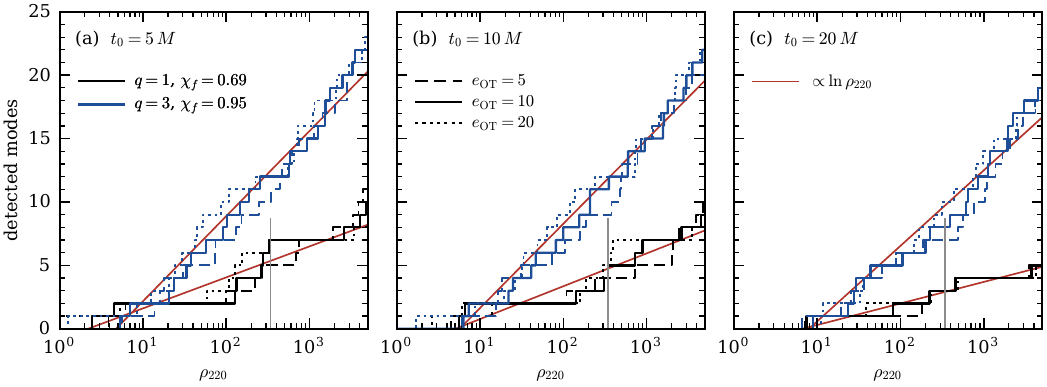}
    \caption{Scaling of the number of detectable modes with the SNR of the fundamental quadrupolar mode, at different ringdown starting times (different panels), for different binary configurations (blue and black lines, see legend), and for different values of $e_{\rm OT}=5,10,20$ (solid, dashed, and dotted). Clearly $e_{\rm OT}$ does not have a significant impact in mode detectability. Changing the ringdown starting time varies the number of detectable modes by a factor of a few; these are mostly $n=2$ overtones that do not become detectable at later starting times. In all cases, the number of detectable modes scales logarithmically with the SNR. }
    \label{fig:scaling}
\end{figure*}

\subsection{Scaling of the number of detectable QNMs}\label{sec:snr_and_t0}

A major advantage of this framework is that we can estimate how the number of detectable QNMs scales with the SNR. Even though our analysis is optimistic, and the quoted values of $\rho_{220}$ are not exactly the total ringdown SNR, an estimate of $N_{\rm det}(\rho_{220},\,q,\,\chi_f)$ can be useful for forecasts for future detectors, and to set a prior for more sophisticated analysis, including e.g. a variable number of QNMs. Figure~\ref{fig:scaling} shows precisely the number of detected modes $N_{\rm det}$ as a function of $\rho_{220}$, for two different binaries (equal-mass and moderately spinning, and unequal mass and highly spinning). We find convincing evidence that the number of detectable QNMs scales logarithmically with the SNR. In fact, we can provide a fit of the form 
\begin{equation}\label{eq:ndet_scaling}
    N_{\rm det} = \Bigl[a_0 - a_1 \ln(1-\chi_f)\Bigr] \ln\Bigl(\frac{q^p \rho_{220}}{\rho_0}\Bigr) \, .
\end{equation}
The fitting parameters are listed in Table~\ref{tab:ndet_fit}. We note that although the exact values of the parameters $a_i,p,\rho_0$ depend on some of our choices (detector, prior, $e_{\rm OT}$), they provide a useful order-of-magnitude estimate. 

\begin{table}
\centering
\begin{tabular}{llllccccc}
\hline\hline
Detector & Prior & $e_{\rm OT}$ & Criterion & $a_0$ & $a_1$ & $\rho_0$ & $p$ & $R^2$ \\
\hline
ET & PN & 10 & Bayes & 1.06 & 0.71 & 25.1 & 0.77 & 0.920 \\
ET & PN & 10 & Info. & 1.26 & 0.76 & 22.5 & 0.75 & 0.929 \\
ET & PN & 10 & Amp. & 0.88 & 0.65 & 30.7 & 0.78 & 0.915 \\
CE& PN & 10 & Bayes & 0.79 & 0.58 & 18.2 & 0.97 & 0.913 \\
A+ & PN & 10 & Bayes & 0.82 & 0.57 & 18.2 & 0.97 & 0.912 \\
LISA & PN & 10 & Bayes & 1.18 & 0.71 & 25.4 & 0.82 & 0.923 \\
ET & PS & 10 & Bayes & 1.24 & 0.51 & 28.1 & 0.74 & 0.912 \\
ET & jaxqualin & 10 & Bayes & 1.09 & 0.76 & 38.0 & 0.70 & 0.906 \\
ET & PN & 5 & Bayes & 1.09 & 0.65 & 24.8 & 0.78 & 0.933 \\
ET & PN & 20 & Bayes & 1.04 & 0.80 & 24.3 & 0.72 & 0.919 \\
\hline\hline
\end{tabular}
\caption{Fit of the number of detected modes, $N_{\rm det}$ to Eq.~\eqref{eq:ndet_scaling}, over $10 \le \rho_{220} \le 5000$ and a grid of $15\times15$ binaries with $1 \le q \le 10$ and $-0.8 \le \chi_1 = \chi_2 \le 0.95$, $t_0 = 10\,M$. Each row changes one analysis choice with respect to our default configuration (first row). In all cases, the $R^2$ value is larger than $0.9$. }
\label{tab:ndet_fit}
\end{table}

Figure~\ref{fig:scaling} also shows that the dependence of the number of detectable modes on the free prior parameter $e_{\rm OT}$ is not strong. Overall, changing $e_{\rm OT}$ by a factor of $4$ amounts to a difference of up to a few modes for $t_0=5M$, and is pretty much negligible for $t_0 = 20M$. This increases our confidence that even though modeling high-$n$ overtones is challenging, even with very accurate NR simulations, the conclusions of our analysis are not sensitive to this. We also highlight that changing the starting time from $t_0=5M$ to $t_0=20M$ can change the number of detectable modes, but not dramatically.

\subsection{Detectable Modes from Principal Directions}\label{sec:channels}

As discussed in Sec.~\ref{sec:criteria_theory}, one possible choice is to give up on detecting individual QNMs. Indeed, QNMs form an ill-conditioned basis and are highly degenerate~\cite{Coleman:2025ipc}. On the other hand, the data itself can select and inform us about the preferred directions that are distinguishable, and these are the principal directions of the design matrix $\tilde{G}$, which define the channels $y_k$. Each channel $y_k$ enters with optimal SNR $s_k$ given by the SVD of the design matrix. Therefore, we can let the data itself teach us the detectable channels $y_k$, and then re-project them into the QNM basis, through 
\begin{equation}
    y_k= w_k^T (P^{-1/2} \theta) \, , \qquad \tilde{G} = N^{-1/2}G P^{1/2} = U S W^T \, ,
\end{equation}
where $w_k$ denotes the $k$-th column of $W$, of which we re-write the definition. Since the prior covariance is diagonal, we define the share of mode $X$ in channel $k$ as 
\begin{equation}
    f_{X,k} = \lvert w_{X,k}\rvert^2 \, , 
\end{equation}
where $w_{X,k}$ denotes the two components of $w_k$ along $P_X^{-1/2}\theta_X$. Notice that if the prior were not diagonal, this re-projection becomes more complicated. Since by construction $W$ is orthogonal, $\sum_X f_{X,k}=1$. This means that we can think of $f_{X,k}$ genuinely as the fraction of the QNM $X$ within the channel $k$. 

\begin{figure}
    \centering
    \includegraphics[width=\columnwidth]{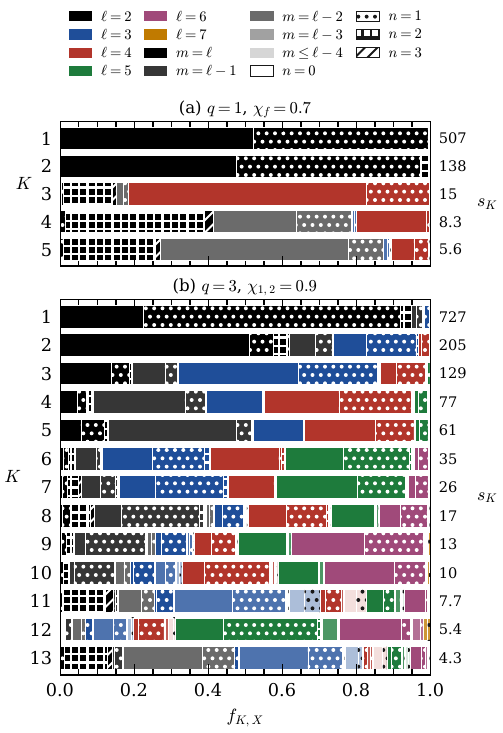}
    \caption{Decomposition of detectable channel pairs in terms of the original QNM basis, for a binary with $q=1,\chi_f=0.7$ (top), and $q=3,\chi_{1,2}=0.9$ (bottom), as detected by ET, where in both cases we fix $\rho_{220} \approx 380$. The singular value associated to each channel pair $s_K$ is shown on the right-hand side. Colors label different $\ell$ modes, and their saturation indicates the azimuthal number $m$. Patterns label the different overtones, with solid color corresponding to the fundamental modes ($n=0$). }
    \label{fig:channels}
\end{figure}

The singular values come together in nearly degenerate pairs, $s_{2K-1}\simeq s_{2K}$, since each complex amplitude enters through its real and imaginary parts. Therefore, we work together with channel pairs. A pair $K$ is observed with SNR $(s_{2K-1}^2+s_{2K}^2)^{1/2}$, and the share of mode $X$ in it is simply $f_{X,K} = (f_{X,2K-1}+f_{X,2K})/2$. In Fig.~\ref{fig:channels} we show the decomposition of the detectable channels onto QNMs for a representative case. 

The order at which different QNMs become detectable can be read from the decomposition of the channel pairs, as in Fig.~\ref{fig:channels}.

In the top panel, we consider an equal-mass binary ($q=1$) with a moderately spinning remnant, as observed by ET. We fix the mass and distance to be comparable to those of GW250114, which lead to $\rho_{220}\approx 380$ when observed by ET. At this SNR, there are $5$ detectable channel pairs, and they can be easily interpreted as: (i)~two channels corresponding mostly to linear combinations of $220$ and $221$ modes; (ii)~a channel that is mostly composed of the $440$ and $441$ modes, and (iii)~two channels which are mostly superpositions of the $222$ and $210$ modes, with smaller contributions also of the $211$ and other QNMs.

It is perhaps more illustrative to consider an unequal-mass ($q=3$) and highly spinning binary, as shown in the lower panel. At this marginal SNR of $\rho_{220} \approx 300$, there are 13 detectable channel pairs, whereas the Bayes criterion predicts $N_{\rm det}=10$ -- three QNMs fewer than the number of channels, i.e., than the number of linear combinations of QNMs that the data can resolve. By analyzing the figure, we notice that the first channel pair is dominated by the $221$, and the second channel by the $220$ mode, which are also the most important QNMs from the usual analysis based on the QNM basis. However, beyond these two, the remaining channel pairs are composed of a variety of QNMs, with no clear dominant contribution. We can recognize among the channel pairs with $K=3,\dots,7$ large contributions of the $210,330,440,331,441,550$ modes, all of which are QNMs that we expect to be detectable. Beyond $K\geq 8$, channels are made up of many different QNMs, where we also find significant contributions coming from different overtones. This aligns with the expectation that overtones, due to their poor quality factors, may not be distinguishable individually, but may leave a noticeable, collective imprint in the ringdown signal.

It is interesting to compare our results with the recent work in~\cite{Watarai:2026sqp}, where the authors perform SVD on a matrix of (normalized) post-merger NR surrogate waveforms sampled at discrete times, where all of the included waveforms have the same remnant spin but different progenitor parameters. They find a steep decrease in the singular values, with the first ``SVD based waveform'' (``SBW,'' corresponding to the largest singular value) capturing a significant portion of the overall temporal structure. They examine the QNM content of the first few SBWs by applying rational filters~\cite{Ma:2022wpv,Ma:2023cwe} to the SBWs and examining the residuals. They find that the fundamental 220 filter removes most of the late-time oscillations of the first SBW, while filtering a combination of overtones leaves smaller residuals for the second and third SBWs. This is broadly consistent with our finding that the 220 is informed within the first one or two channel pairs, with overtones constituting sub-leading channel pairs (this is more clearly the case when we examine systems with $\chi_f=0.7$, which is the remnant spin most thoroughly explored in~\cite{Watarai:2026sqp}; the higher remnant spin of the event shown in the bottom panel of Fig.~\ref{fig:channels} boosts the quality factors, and therefore the presence of overtones and higher harmonics, in earlier channels). A crucial difference between our results is that the authors of~\cite{Watarai:2026sqp} intentionally work with the full post-merger signal, composed of nonlinear modes, tails, and other nonmodal content, in addition to linear QNMs, whereas we intentionally consider only the latter. Further work in comparing our results could illuminate questions such as the role of nonmodal content in shaping the overall ringdown signal, and how much a ``universal temporal structure'' is driven by pure QNM content. 

\begin{figure*}
    \centering
    \includegraphics[width=\linewidth]{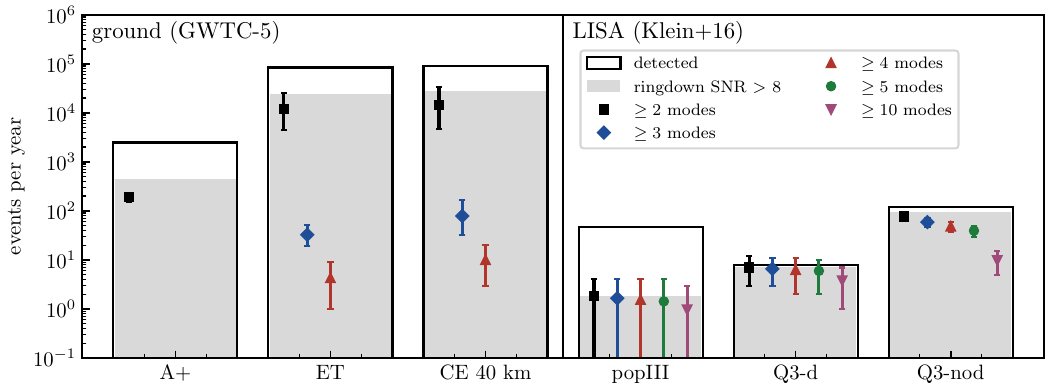}
    \caption{Expected number of events per year with more than $2,3,4,5$, and $10$ detectable QNMs for different ground-based detectors, assuming the binary BH population of the GWTC-5 catalog~\cite{ligo_scientific_collaboration_2026_20292639}, and for LISA, assuming different populations~\cite{Barausse:2012fy,Klein:2015hvg}. The height of the columns shows the number of detectable GW events, and the height of the shaded bar the number of events with a detectable ringdown ($\rho_{220}>8$). For ground-based future detectors, a large fraction of events will allow for multimode detections, but few of them will allow the detection of more then $4$ modes. LISA will observe very loud supermassive BH binary mergers, for most of which we will be able to detect even more than $10$ modes, and the uncertainty lies mostly on the population models. All results quoted in this figure assume a ringdown start time $t_0=10M$, and $e_{\rm OT}=10$. }
    \label{fig:forecast}
\end{figure*}

\subsection{Forecasting QNM Detection}\label{sec:forecast}

Our main result is a tool for determining how many and which QNMs can reasonably be included in a model of the ringdown at different SNRs and for events with different binary parameters. However, for the purpose of understanding our ability to do BH spectroscopy in the upcoming decades, we also find it instructive to study how many binary BH events observed by the various detectors will have more than one detectable QNM. Two modes are required to perform a consistency test of GR based on the ringdown alone, with each additionally measured QNM providing stronger constraints on the underlying theory of gravity. 

Our results are given in Fig.~\ref{fig:forecast}. In the left panel, we show results for improved (current) and next-generation ground-based detectors. The populations of binary BH events are taken from draws of the population distributions inferred from GWTC-5~\cite{ligo_scientific_collaboration_2026_20292639}. We show the total number of detected events per year in the large, unshaded bars; the fraction of these events with a detectable ringdown ($\rho_{220}>8$) is indicated by the gray shaded portions. We then add different colored and shaped markers for the number of events with greater than or equal to 2, 3, 4, 5, and 10 detectable QNMs, with error bars denoting the 5th and 95th percentiles of the counts. Here we see that even significant improvements to the current LVK network (i.e., attaining A$+$ sensitivity) will not allow us to see more than 2 QNMs (black squares), where we again use the LOO Bayes factor criterion. With third-generation detectors, there are $\mathcal{O}(10)$ events that are expected to have 3 or more detectable QNMs (blue diamonds), and a few events that could have 4 or more detectable QNMs (red triangles). 

The prospects are significantly brighter for LISA. We take three hypothetical massive binary BH populations from~\cite{Barausse:2012fy,Klein:2015hvg}. The ``popIII'' model assumes massive BHs in the LISA band to have formed from population~III star remnants, and to therefore have lighter seeds than the ``Q3-d'' and ``Q3-nod'' models, which assume the BHs to have formed from the direct collapse of massive protogalactic disks. There are therefore fewer events with detectable ringdown in the ``popIII'' model as compared to the other two (the ringdown of these lower-mass sources is largely out of band for LISA). For all three models, however, whenever the ringdown is detectable, there will generally be at least three or more detectable QNMs, with a significant fraction having up to 10 detectable modes. 

We conclude this section with a comparison to the recent work in~\cite{Pitte:2026hfa}. This work employs various detection criteria as well as full Bayesian inference, including inference with a Reversible-Jump Markov Chain Monte Carlo (RJMCMC) sampler, to investigate the number of detectable QNMs in a massive LISA event ($M_{\rm total}=1.5\times10^6M_\odot,\rho_{\rm ringdown} \approx400$). The different criteria and samplers yield somewhere between $\sim 9-11$ detected QNMs, depending on the injected waveform (a superposition of damped sinusoids, deemed ``analytic model,'' or full NR waveform). Applying our pipeline to the same system ($q=4,\,\chi_1 = \chi_2 = 0.4$, with $\rho_{220}=400$ and $t_0=20M_f$), we instead get 6 modes. Some of this discrepancy is simply due to the fact that the analysis in~\cite{Pitte:2026hfa} includes two quadratic QNMs, $(220\times220)$ and $(220\times330)$, both of which are found in the analytic model (the latter is also found in the NR waveform). There is also some subtlety in the effect of the prior on the RJMCMC results in particular; when using a log Bayes factor criterion, the author finds only 8 modes for both waveforms, closer to our count of 6; comparing our list of detected modes with $\quad \mathbb{E}_d[\ln \mathcal{B}_X] \geq 2.5$ against their Fig.~7, we do not have the $331,211,$ or $550$ at this SNR, and we find the $200$ where they do not. The latter is relatively straightforward to explain, as they only consider modes from a pre-determined list of 13 QNMs which do not include anything in the $(2,\,0)$ harmonic. If we raise $e_{\rm OT}$ from its default 10 to 20, we find the $331$ (before finding the $200$, in fact); the $550$ and $211$ are found next after these QNMs, at $\rho_{220}\approx730$ and $1750$, respectively, leaving us with a list that agrees with~\cite{Pitte:2026hfa}. In short, we find agreement with this work for lower-$\ell$-and-$n$ (i.e., higher-amplitude) QNMs, whereas our results for high-$\ell$-and-$n$ modes do not agree as well, and the level of agreement depends quite sensitively on prior choices. Another important distinction between the analyses is our parametrization of the QNM amplitudes in terms of real and imaginary parts, whereas the typical treatment of absolute value and phase are used in~\cite{Pitte:2026hfa}. The full implications of these different choices, and particularly how the priors in each case may impact results differently for low-SNR signals, is left for future studies. What we stress for now is the fact that we can generate a comparison against other models in five or less seconds, cheaply modifying components of the analysis such as the prior choice and detection criteria thresholds to investigate the potential reasons behind QNMs being detected or not at a given SNR. This comparison also illustrates the benefit of our pipeline in being able to flag the detection of potentially unexpected modes (in this case, the $200$), which cannot occur when one is restricted to a pre-existing list of candidate modes.

\section{Conclusions}\label{sec:conclusions}

When one takes the extrinsic and final BH parameters to be fixed, as will effectively be the case for high-SNR ringdown events, then the ringdown signal is linear in the QNM amplitudes. By further taking the QNM amplitudes to be drawn from Gaussian distributions (and assuming stationary Gaussian noise, as is typical), we show that the criteria of interest for establishing the detection of QNMs can be written down analytically. This allows us to cheaply investigate which modes, out of hundreds of candidate QNMs, will be detectable by different GW detectors, given binary BH mergers with different progenitor parameters. Our framework naturally allows for the investigation of effects such as different starting times and different prior assumptions on the QNM amplitudes. We illustrate how the question of how many and which QNMs are detectable at a given SNR depends on the binary parameters, including mass ratio, spins, and inclination, and we provide a rough fit for the number of detectable QNMs in terms of these parameters and $\rho_{220}.$ We comment on the possibility of attempting to detect \emph{channels} (i.e., linear combinations of QNM amplitudes) rather than individual QNMs. Finally, we use our framework to forecast the number of binary BH events observed by ground- and space-based detectors that will have two or more observable QNMs. 

The goal of establishing which QNMs are detectable in a given BH ringdown signal is hampered by subtleties and systematics~\cite{Baibhav:2023clw, Berti:2025hly}, precluding straightforward answers without careful attention to the choice in starting time, prior information, and metrics used to establish detectability. Our framework allows the user to systematically investigate the impact of these different subtleties and forecast the number of detectable modes based on their preferred criterion. Most importantly, perhaps, we provide a tool that allows the user to quickly establish a list of QNMs that can reasonably be included in data analysis for a real ringdown event. This protects the analysis from the dangers of either over- or under-fitting the signal, and consequently obtaining spurious or biased results. This utility will become increasingly important as we look to extremely high-SNR ringdown events observed with XG detectors~\cite{Pitte:2026hfa}. Our code is publicly available at~\cite{mqnm:2026},
and can be used by anyone wanting to explore the pure QNM content of current and future ringdown signals.

\begin{table*}
\footnotesize
\renewcommand{\arraystretch}{1.25}
\begin{ruledtabular}
\begin{tabular}{clcl}
$(\ell, m)$ & $k_{\ell m}(\nu)$ & $p_{\ell m}$ & $s_{\ell m}$ \\
\hline
$(2,2)$ & $-\frac{107}{42} + \frac{55}{42}\nu$ & 3 & $-2S - \frac{2}{3}\delta\Sigma$ \\
$(2,1)$ & $-\frac{17}{28} + \frac{5}{7}\nu$ & 1 & $\frac{3}{2}\Sigma$ \\
\hline
$(3,3)$ & $-4 + 2\nu$ & 3 & $-\frac{7}{2}\delta S - \frac{3}{2}(1-3\nu)\Sigma$ \\
$(3,2)$ & $\bigl(-\frac{193}{90} + \frac{145}{18}\nu - \frac{73}{18}\nu^2\bigr)/(1-3\nu)$ & 1 & $2(S + \delta\Sigma)$ \\
$(3,1)$ & $-\frac{8}{3} - \frac{2}{3}\nu$ & 3 & $\frac{1}{2}\delta S + \frac{5}{2}(1-3\nu)\Sigma$ \\
\hline
$(4,4)$ & $\bigl(-\frac{593}{110} + \frac{1273}{66}\nu - \frac{175}{22}\nu^2\bigr)/(1-3\nu)$ & 3 & $-\frac{76}{15}(1-3\nu)S - \frac{12}{5}\delta(1-2\nu)\Sigma$ \\
$(4,3)$ & $\bigl(-\frac{39}{11} + \frac{1267}{132}\nu - \frac{131}{33}\nu^2\bigr)/(1-2\nu)$ & 1 & $\frac{5}{2}\bigl[\delta S + (1-3\nu)\Sigma\bigr]$ \\
$(4,2)$ & $\bigl(-\frac{437}{110} + \frac{805}{66}\nu - \frac{19}{22}\nu^2\bigr)/(1-3\nu)$ & 3 & $-\frac{4}{15}(1-3\nu)S + \frac{12}{5}\delta(1-2\nu)\Sigma$ \\
$(4,1)$ & $\bigl(-\frac{101}{33} + \frac{337}{44}\nu - \frac{83}{33}\nu^2\bigr)/(1-2\nu)$ & 1 & $\frac{5}{2}\bigl[\delta S + (1-3\nu)\Sigma\bigr]$ \\
\hline
$(5,5)$ & $\bigl(-\frac{263}{39} + \frac{688}{39}\nu - \frac{256}{39}\nu^2\bigr)/(1-2\nu)$ & 3 & $-\frac{20}{3}\delta(1-2\nu)S - \frac{10}{3}(1-5\nu+5\nu^2)\Sigma$ \\
$(5,4)$ & $\bigl(-\frac{4451}{910} + \frac{3619}{130}\nu - \frac{521}{13}\nu^2 + \frac{339}{26}\nu^3\bigr)/(1-5\nu+5\nu^2)$ & 1 & $3\bigl[(1-3\nu)S + \delta(1-2\nu)\Sigma\bigr]$ \\
$(5,3)$ & $\bigl(-\frac{69}{13} + \frac{464}{39}\nu - \frac{88}{39}\nu^2\bigr)/(1-2\nu)$ & 3 & $-\frac{4}{3}\delta(1-2\nu)S + 2(1-5\nu+5\nu^2)\Sigma$ \\
$(5,2)$ & $\bigl(-\frac{3911}{910} + \frac{3079}{130}\nu - \frac{413}{13}\nu^2 + \frac{231}{26}\nu^3\bigr)/(1-5\nu+5\nu^2)$ & 1 & $3\bigl[(1-3\nu)S + \delta(1-2\nu)\Sigma\bigr]$ \\
$(5,1)$ & $\bigl(-\frac{179}{39} + \frac{352}{39}\nu - \frac{4}{39}\nu^2\bigr)/(1-2\nu)$ & 3 & $\frac{4}{3}\delta(1-2\nu)S + \frac{14}{3}(1-5\nu+5\nu^2)\Sigma$ \\
\hline
$(6,6)$ & $\bigl(-\frac{113}{14} + \frac{91}{2}\nu - 64\nu^2 + \frac{39}{2}\nu^3\bigr)/(1-5\nu+5\nu^2)$ & 3 & $-\frac{58}{7}(1-5\nu+5\nu^2)S - \frac{30}{7}\delta(1-4\nu+3\nu^2)\Sigma$ \\
$(6,5)$ & $\bigl(-\frac{149}{24} + \frac{349}{12}\nu - \frac{409}{12}\nu^2 + \frac{29}{3}\nu^3\bigr)/(1-4\nu+3\nu^2)$ & 1 & $\frac{7}{2}\bigl[\delta(1-2\nu)S + (1-5\nu+5\nu^2)\Sigma\bigr]$ \\
$(6,4)$ & $\bigl(-\frac{93}{14} + \frac{71}{2}\nu - 44\nu^2 + \frac{19}{2}\nu^3\bigr)/(1-5\nu+5\nu^2)$ & 3 & $-\frac{18}{7}(1-5\nu+5\nu^2)S + \frac{10}{7}\delta(1-4\nu+3\nu^2)\Sigma$ \\
$(6,3)$ & $\bigl(-\frac{133}{24} + \frac{301}{12}\nu - \frac{329}{12}\nu^2 + 7\nu^3\bigr)/(1-4\nu+3\nu^2)$ & 1 & $\frac{7}{2}\bigl[\delta(1-2\nu)S + (1-5\nu+5\nu^2)\Sigma\bigr]$ \\
$(6,2)$ & $\bigl(-\frac{81}{14} + \frac{59}{2}\nu - 32\nu^2 + \frac{7}{2}\nu^3\bigr)/(1-5\nu+5\nu^2)$ & 3 & $\frac{6}{7}(1-5\nu+5\nu^2)S + \frac{34}{7}\delta(1-4\nu+3\nu^2)\Sigma$ \\
$(6,1)$ & $\bigl(-\frac{125}{24} + \frac{277}{12}\nu - \frac{289}{12}\nu^2 + \frac{17}{3}\nu^3\bigr)/(1-4\nu+3\nu^2)$ & 1 & $\frac{7}{2}\bigl[\delta(1-2\nu)S + (1-5\nu+5\nu^2)\Sigma\bigr]$ \\
\hline
$(7,7)$ & $\bigl(-\frac{319}{34} + \frac{2225}{51}\nu - \frac{2558}{51}\nu^2 + \frac{230}{17}\nu^3\bigr)/(1-4\nu+3\nu^2)$ & -- & -- \\
$(7,6)$ & $0$ & 1 & $4\bigl[(1-5\nu+5\nu^2)S + \delta(1-4\nu+3\nu^2)\Sigma\bigr]$ \\
$(7,5)$ & $\bigl(-\frac{271}{34} + \frac{1793}{51}\nu - \frac{1838}{51}\nu^2 + \frac{134}{17}\nu^3\bigr)/(1-4\nu+3\nu^2)$ & -- & -- \\
$(7,4)$ & $0$ & 1 & $4\bigl[(1-5\nu+5\nu^2)S + \delta(1-4\nu+3\nu^2)\Sigma\bigr]$ \\
$(7,3)$ & $\bigl(-\frac{239}{34} + \frac{1505}{51}\nu - \frac{1358}{51}\nu^2 + \frac{70}{17}\nu^3\bigr)/(1-4\nu+3\nu^2)$ & -- & -- \\
$(7,2)$ & $0$ & 1 & $4\bigl[(1-5\nu+5\nu^2)S + \delta(1-4\nu+3\nu^2)\Sigma\bigr]$ \\
$(7,1)$ & $\bigl(-\frac{223}{34} + \frac{1361}{51}\nu - \frac{1118}{51}\nu^2 + \frac{38}{17}\nu^3\bigr)/(1-4\nu+3\nu^2)$ & -- & -- \\
\end{tabular}
\end{ruledtabular}
\caption{PN corrections to the harmonic amplitudes in~\eqref{eq:PN_ratio}, relative to $c_{\ell+\epsilon}(\nu)$. Here $k_{\ell m}(\nu)$ is the nonspinning 1PN coefficient~\cite{Blanchet:2013haa}, and
$s_{\ell m}v^{p_{\ell m}}$ the leading spin-orbit term~\cite{Henry:2022dzx}. In the table, we define $S = (m_1^2\chi_1 + m_2^2\chi_2)/M^2$, $\Sigma = (m_2\chi_2 - m_1\chi_1)/M$ and
$\delta = (m_1 - m_2)/M$, with $M = m_1 + m_2$. A dash in the table means that those terms were not computed in the references listed; since these terms only affect the already largely suppressed $\ell=7$ multipoles, we do not expect them to have a major impact on our results.}
\label{tab:pn}
\end{table*}

\begin{figure*}
    \centering
    \includegraphics[width=\linewidth]{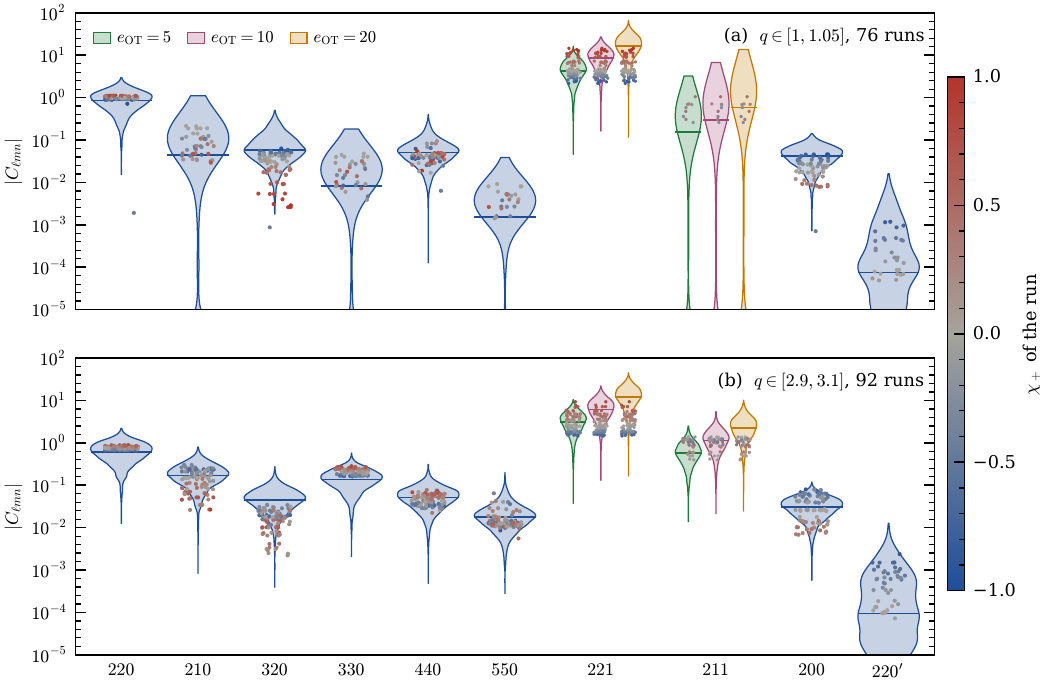}
    \caption{Amplitude prior of the (absolute value of the) QNM amplitudes $p(|C_{\ell m n}|)$ (blue violins) compared to the QNM amplitudes extracted from NR simulations~\cite{Cheung:2023vki} (colored dots). The top (respectively, bottom) panels show aligned-spins NR simulations from the SXS catalog with equal masses (with unequal masses $q \approx 3$), and the color of the dots indicates the spin $\chi_+$. Each column shows a different QNM, and for the overtones we also show the three different choices of the $e_{\rm OT}$ parameter as violins of different colors. The figure shows that the QNMs fitted from NR simulations look to a resonable approximation like samples drawn from this prior.}
    \label{fig:prior_vs_nr}
\end{figure*}

There are numerous directions for future work, including further exploration of different prior choices for the QNM amplitudes. We also have not at present included quadratic QNMs, which are expected to have a significant presence in high-SNR ringdowns~\cite{Yang:2025ror,Yang:2026eod,Yi:2024elj,Khera:2024bjs,Lagos:2024ekd,Pitte:2026hfa}. One reason to do so is that, if we assume that the signal is described by GR, and that the remnant object is a Kerr BH, not only the frequency but also the amplitude of the quadratic mode is completely determined by the theory, and hence including nonlinear modes does not add free parameters to the model. This trivializes the statistical criteria considered here, since all analyze the effect of individual free parameters. There are two options to go beyond this difficulty. The first is to insist in letting the amplitude of the nonlinear modes be a new free parameter of the theory, in which case our framework is readily applicable; we note that setting priors in this case is simpler, since one could just set a prior in the coupling coefficient being a number of $\mathscr{O}(1)$, invoking naturalness arguments. Alternatively, one could consider adding nonlinear modes without increasing the dimensionality of the parameters of the model, and then comparing the performance of the two models against NR injections.

A more challenging extension is to consider misaligned spins. Our theoretical framework extends to that case, but the effects of precession in the signal are not captured by any of our three prior presets. One could nevertheless build a new prior that accounts for precession built from the results of~\cite{Zhu:2023fnf, Nobili:2025ydt} for those modes that can be identified from NR simulations, though we note that the coverage of parameter space in this case remains quite limited. 

\section*{Acknowledgments}

We thank Benjamin Wandelt for very informative discussions at the outset of this work.
We also thank Jason Boynewicz, Anna Brandenberger, Vitor Cardoso, Giada Caneva Santoro, Mark Cheung, Eliot Finch, Francesco Iacovelli, Max Isi, Simon Maenaut, Lorena Magaña Zertuche, and Aaron Zimmerman for valuable discussions. 

We are supported by NSF Grants No.~AST-2606672, No.~PHY-2513337, No.~PHY-090003, and No.~PHY-20043, by the Simons Foundation [MPS-SIP-00001698, E.B.], and by the Simons Foundation International [SFI-MPS-BH-00012593-02]. S.Y. is supported by the
NSF Graduate Research Fellowship Program under Grant
No. DGE2139757 and by a William H. Miller III
Graduate Fellowship. This project has received funding from the European Union’s Horizon Europe research and innovation programme under the Marie Skłodowska-Curie Staﬀ Exchanges grant agreement No.~101299389 (STRONG).

This work used Anvil at Purdue through allocation PHY260445 from the Advanced Cyberinfrastructure Coordination Ecosystem: Services \& Support (ACCESS) program, which is supported by U.S. National Science Foundation grants 2138259, 2138286, 2138307, 2137603, and 2138296.

This work was supported in part by a grant of access to OpenAI models through the ChatGPT for Academic Researchers program.
We acknowledge the use of Claude Opus 5.5 (Anthropic) in developing the code, running parts of the analysis, and preparing figures. The code and results were reviewed by the authors, who wrote the text and take full responsibility for the content. 
\appendix 

\section{Prior Validation and Comparison}\label{app:prior}

In the main text, we discuss three different prior choices for the QNM amplitudes that are already included as options in our code. For completeness, in Table~\ref{tab:pn} we list the coefficients $k_{\ell m}$ and $s_{\ell m}$, taken from~\cite{Blanchet:2013haa, Henry:2022dzx}, that were used in the PN ratio prior (Eq.~\eqref{eq:PN_ratio}).

In Fig.~\ref{fig:prior_vs_nr} we compare the PN prior with the amplitudes fitted from NR simulations for equal-mass binaries (top) and for $q\approx 3$ (bottom). The blue violins show the PN prior for each of the different modes, and the dots represent fitted QNM amplitudes from Ref.~\cite{Cheung:2023vki}. In at least $90\%$ of the simulations the QNM amplitudes fall within the central $95\%$ of the prior. Therefore, most of the QNM amplitudes extracted from NR look like typical draws from this prior. Notice that for $q=1$ the odd-$m$ violins extend to very small amplitudes. Indeed, there are simulations with equal spins, for which these modes vanish. We also show the three different choices of $e_{\rm OT}$. The highest value $e_{\rm OT}=20$ clearly overestimates the amplitude of the first overtone (those with $n=1$). However, as demonstrated in Fig.~\ref{fig:scaling}, this does not significantly alter our results, and allows for higher flexibility for the overtones with $n>1$. We highlight that, although not shown here, the other prior presets (PS and \emph{jaxqualin}) are in even better agreement with the NR-extracted QNM amplitudes. 

\begin{figure}
    \centering
    \includegraphics[width=\columnwidth]{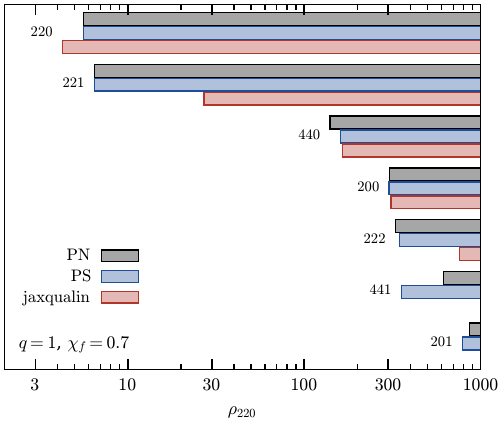}
    \caption{Comparison of the three different priors for an equal-mass, moderately spinning binary, as detected by ET. The horizontal axis shows the SNR $\rho_{220}$ at which different QNMs (as labeled) become detectable for the \emph{PN} (black), \emph{PS} (blue), and \emph{jaxqualin} (red) priors. }
    \label{fig:priors}
\end{figure}

Finally, we study the dependence on the prior choice. We highlight that our goal is not to argue that the three prior presets shown here are necessarily preferable, but instead to show three different ways of constructing priors for the QNM amplitudes of (virtually) \emph{all} QNMs, even those that cannot be extracted accurately from NR simulations. Our code is modular and allows users to easily change the prior design. Nevertheless, in Fig.~\ref{fig:priors} we show that for an equal mass, moderately spinning binary, the list of detectable modes, as well as the SNR at which different QNMs become detectable, are not too sensitive to the prior choice. Perhaps the most striking result is that the \emph{jaxqualin} prior only sees the overtones much later than the $2$ other priors. Since this is the prior best calibrated to NR-extracted amplitudes, this means that our results are, if anything, overly optimistic regarding overtone detectability. The \emph{jaxqualin} prior would not detect the $441$ and $201$ modes for signals with $\rho_{220}=1000$, whereas the two other priors would detect them. 

\section{Comparison between detection criteria}\label{app:criteria}

Throughout the main text, we focus on finding the number of detectable QNMs as determined by the LOO Bayes Criterion in Eq.~\eqref{eq:bayes_criteria}. In this Appendix, we explore how utilizing the different detection criteria introduced in Sec.~\ref{sec:criteria_theory} would affect the number of QNMs found to be detectable.

\begin{figure}
    \centering
    \includegraphics[width=\linewidth]{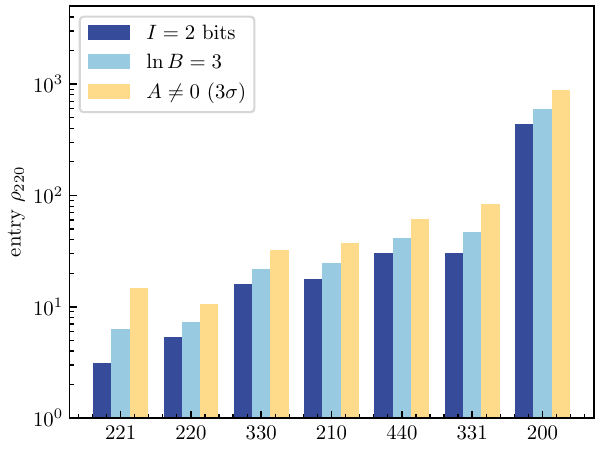}
    \caption{We compare the different detection criteria discussed in this work by studying at which SNR (scaled to the SNR of the $220$ mode) different modes become detectable. 
    Overall, the information criterion~\eqref{eq:info_criteria} is the most optimistic, and the amplitude criterion~\eqref{eq:amplitude_criteria} the most stringent. However, except for the first overtone ($221$), the three criteria rarely differ by more than a factor of $2$ in SNR. 
    We consider an unequal-mass binary BH with mass ratio $q=3$, aligned spins, and high remnant spin $\chi_f=0.95$, as seen by ET with inclination $\iota=0.78$ and remnant mass $M_f=68.1 M_\odot$ in the detector frame. We set $t_0=10M$ as the ringdown starting time, and we fix the overtone prior scale at $e_{\rm OT}=10$.}
    \label{fig:detection_criteria}
\end{figure}

In Fig.~\ref{fig:detection_criteria}, we show the $220$ SNR at which different QNMs become detectable according to the three criteria discussed in Sec.~\ref{sec:criteria_theory}. It is evident from the figure that the three criteria are in reasonable agreement, with the amplitude criterion being the most difficult to satisfy. Notably, our results suggest that if one finds a log Bayes factor of three or higher in favor of a mode's presence over its absence, then the information gain on the mode's amplitude has been sizable (i.e., the error ellipse on the amplitude has been shrunk by at least a factor of 4). To further constrain the amplitudes well enough such as to exclude zero with $3\sigma$ certainty, a factor of roughly 1.5-2.5 increase in the SNR will generally be required.

\section{Numerical Relativity Injections}\label{app:compare_NR}

\begin{figure*}[t!]
    \centering
    \includegraphics[width=\linewidth]{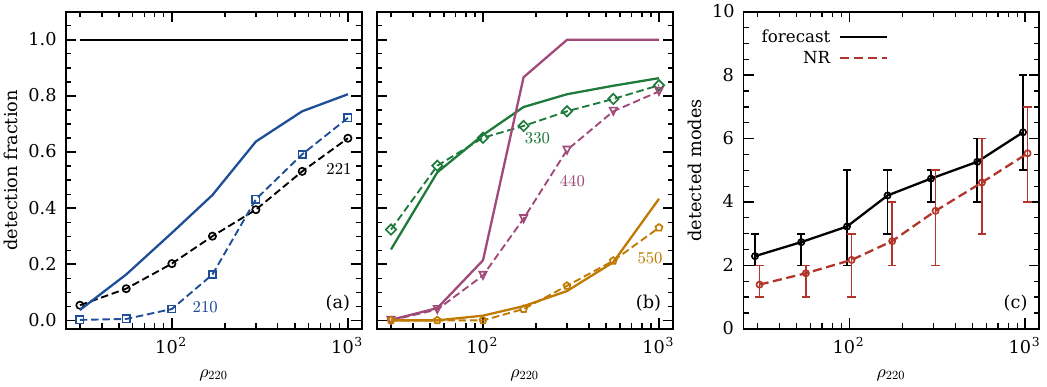}
    \caption{Forecast against NR injections. The left and central panels show the fraction of NR simulations in which a given QNM (see labels) is detected, as a function of $\rho_{220}$. Our forecast, based on averaging over the linear Gaussian model, is shown with solid lines, and is in good agreement with the NR realizations (dashed lines). The only exception is the $221$ mode, which our forecast tends to overestimate. The right panel shows the total number of detected modes as a function of $\rho_{220}$. The forecast predicts on average more modes than the injections recover.}
    \label{fig:nr_validation}
\end{figure*}

Our results rely on the hypothesis that the model (including our prior design) is a good representation of the ringdown of BH mergers. This means, in particular, that the Bayesian criterion~\eqref{eq:bayes_criteria} is a good approximation if instead of taking $d$ as sampled from our model~\eqref{eq:model}, we take $d$ from NR simulations 
injected into detector noise at different SNRs. Does the expected fraction of runs where a certain mode becomes detectable scale in a similar way with the SNR? Does the total number of detected modes agree with the forecast? Our answers to these questions are affirmative, as shown in Fig.~\ref{fig:nr_validation}. 

In more detail, we consider $593$ aligned-spin, quasi-circular, binary BH simulations from the most recent SXS catalog~\cite{SXSPackage_v2026.0.6,SXSCatalogPaper_3,SXSCatalogData_3.0.0}. We inject them into the ET-D configuration with inclination $\iota=0.78$, including all the available harmonics (we exclude the $m=0$ modes, which are sensitive to numerical artifacts in waveforms without Cauchy-characteristic evolution), at different luminosity distances in order to scan the space of $\rho_{220}$. We always start the analysis at $t_0=10M_f$. We inject each of the simulations into $20$ different realizations of the noise $n$. For each of these simulated data $d$, we compute directly the LOO Bayes factor of each of the QNMs using Eq.~\eqref{eq:lnB}. If the NR simulation is accurately represented by the model~\eqref{eq:model}, then the average over the $20$ noise realizations should approximately coincide with the result of Eq.~\eqref{eq:bayes_criteria}. If it does not, there are two possibilities: (i)~the prior for the amplitudes does not accurately represent reality, or (ii)~there is some correlation between certain QNM content and nonmodal or nonlinear effects, which are omitted from the model~\eqref{eq:model}. 

The left and central panels of Fig.~\ref{fig:nr_validation} show our results for some selected modes. We see that in most cases the solid (forecast) and dashed (injected data, averaged over $20$ noise realizations) lines are in good agreement; if anything, the forecast is too optimistic, as expected. We note some exceptions: the forecast for detectability of the $221$ mode is too optimistic. The reason is that the PN prior with $e_{\rm OT}=10$, used in Fig.~\ref{fig:nr_validation}, overestimates the amplitude of the first overtone (see Fig.~\ref{fig:prior_vs_nr}). The \emph{jaxqualin} prior does not suffer from this problem, and is in closer agreement with the NR injections. Secondly, the $330$ and the $550$ modes are, at times, more often detected in the injections than in our model based only on linear QNMs. We believe that our PN prior is sufficiently accurate for these modes, but nonmodal or nonlinear effects are present, and they can be mistaken by a larger amplitude of certain QNMs. 

The right panel shows the total number of detected modes (averaged over the injections) as a function of the SNR. Our forecast (black line) predicts more QNMs on average than we detect when injecting NR simulations: again, if anything, our forecast is optimistic. This, together with the calibration of the prior in Fig.~\ref{fig:prior_vs_nr}, supports the conclusion that the present framework provides an accurate upper bound on the number of detectable QNMs.

\bibliography{how_many_qnms}
\bibliographystyle{unsrturl}

\end{document}